\documentclass{asl}

\usepackage{amssymb}
\usepackage{mathrsfs}
\usepackage{graphicx}
\usepackage{xcolor} 
\usepackage{bussproofs}
\usepackage{tikz}
\usetikzlibrary{arrows,positioning,calc}
\usepackage{enumitem}
\usepackage{changepage} 
\usepackage{hyperref}

\newif\ifshownotes
\shownotestrue

\newcommand{\iffi}{iff }
\newcommand{\set}[1]{\{#1\}}
\newcommand{\sat}{\vDash}
\newcommand{\nsat}{\not\vDash}

\newcommand{\atm}{\mathsf{Atm}}
\newcommand{\lang}{\mathscr{L}}
\newcommand{\iimp}{\rightarrow}
\newcommand{\inot}{\neg}
\newcommand{\dia}{\Diamond} 
\newcommand{\sufo}{\mathsf{sufo}}

\newcommand{\gl}{\mathsf{GL}}
\newcommand{\igl}{\mathsf{IGL}}
\newcommand{\grz}{\mathsf{Grz}}
\newcommand{\igrz}{\mathsf{IGrz}}

\newcommand{\isfour}{\mathsf{IS4}}
\newcommand{\ik}{\mathsf{IK}}
\newcommand{\grzax}{\mathsf{grz}}

\newcommand{\mint}[1]{[\![#1]\!]} 
\newcommand{\gtr}[1]{#1^{\ast}} 

\newcommand{\inp}{\bullet} 
\newcommand{\outp}{\circ}  

\newcommand{\pol}{\mathsf{x}}   
\newcommand{\ns}{\mathcal{G}}

\newcommand{\nsii}{\mathcal{H}}
\newcommand{\nsiii}{\mathcal{K}}

\newcommand{\sbl}{\{}
\newcommand{\sbr}{\}}
\newcommand{\names}{\mathbb{N}^{*}}
\newcommand{\namei}{\sigma}
\newcommand{\nameii}{\tau}
\newcommand{\nameiii}{\rho}
\newcommand{\rt}{\varepsilon}   
\newcommand{\nfunc}[1]{n_{#1}}  
\newcommand{\tr}[1]{T_{#1}}
\newcommand{\chd}{\lessdot}

\newcommand{\rch}{\twoheadrightarrow}
\newcommand{\rchs}{\lessdot^{+}} 
\newcommand{\down}{\downarrow}
\newcommand{\mc}{\mathsf{c}} 
\newcommand{\mi}{\mathsf{i}} 
\newcommand{\cre}[1]{\prec_{#1}} 
\newcommand{\branch}{\mathbf{B}}
\newcommand{\prf}{\pi}
\newcommand{\der}{\delta}
\newcommand{\budset}{\mathsf{bud}}

\newcommand{\id}{\mathsf{id}}
\newcommand{\botl}{{\bot}^{\bullet}}
\newcommand{\conl}{{\land}^{\bullet}}
\newcommand{\conr}{{\land}^{\circ}}
\newcommand{\disl}{{\lor}^{\bullet}}
\newcommand{\disr}{{\lor}^{\circ}}
\newcommand{\iimpl}{{\iimp}^{\bullet}}
\newcommand{\iimpr}{{\iimp}^{\circ}}
\newcommand{\boxl}{{\Box}^{\bullet}}
\newcommand{\boxr}{{\Box}^{\circ}}
\newcommand{\dial}{{\dia}^{\bullet}}
\newcommand{\diar}{{\dia}^{\circ}}

\newcommand{\ngrz}{\mathsf{NSGrz}}
\newcommand{\nigrz}{\mathsf{NSIGrz}}
\newcommand{\nwf}[1]{{#1}_{\infty}}
\newcommand{\cyc}[1]{{#1}_{\mathsf{cyc}}}
\newcommand{\provesnwf}{\Vdash}

\newcommand{\subtr}[2]{#1{\upharpoonright}#2}
\newcommand{\unr}[1]{\mathsf{unr}(#1)} 
\newcommand{\gm}{\mathfrak{G}}
\newcommand{\prover}{\textsc{Prover}}
\newcommand{\refuter}{\textup{Refuter}}
\newcommand{\satp}{\mathsf{Sat}}
\newcommand{\strp}{\mathfrak{p}} 
\newcommand{\strr}{\mathfrak{r}}              

\newcommand{\F}{\mathcal{F}}
\newcommand{\M}{\mathcal{M}}
\newcommand{\V}{\mathcal{V}}
\newcommand{\R}{\mathcal{R}}
\newcommand{\W}{\mathcal{W}}
\newcommand{\Rr}{\R^{\downarrow}} 

\newcommand{\logic}{\mathsf{X}}
\newcommand{\nx}{\mathsf{NS}\logic}

\newtheorem{innercustomlem}{Lemma}
\newenvironment{customlem}[1]
  {\renewcommand\theinnercustomlem{#1}\innercustomlem}
  {\endinnercustomlem}
  
  \newtheorem{innercustomthm}{Theorem}
\newenvironment{customthm}[1]
  {\renewcommand\theinnercustomthm{#1}\innercustomthm}
  {\endinnercustomthm}

\newcommand{\ru}{\mathsf{r}}
\newcommand{\nscon}{\mathcal{N}}
\newcommand{\nsbud}{\mathcal{B}}

\newcommand\nspos{\mathcal{P}}

\newcommand{\nameiv}{\xi}
\newcommand{\cut}{\mathsf{cut}}

\theoremstyle{plain}
\newtheorem{theorem}{Theorem}[section]
\newtheorem{lemma}[theorem]{Lemma}
\newtheorem{proposition}[theorem]{Proposition}
\newtheorem{corollary}[theorem]{Corollary}
\theoremstyle{definition}
\newtheorem{definition}[theorem]{Definition}
\newtheorem{example}[theorem]{Example}
\theoremstyle{remark}

\setlist{itemsep=1pt, topsep=3pt}
\setlist[enumerate,1]{label=\textup{(\arabic*)}, ref=\textup{(\arabic*)}, leftmargin=*}
\setlist[enumerate,2]{label=\textup{(\alph*)}, ref=\textup{(\alph*)}, leftmargin=*}
\setlist[itemize]{leftmargin=*}
\renewcommand{\subjclassname}{\textup{2020} Mathematics Subject Classification}

\begin{document}

\title[Unraveling Loops, Recognizing Cycles]{Unraveling Loops, Recognizing Cycles: Cyclic Nested Sequents for (Intuitionistic) Grzegorczyk Logic}

\author{Tim S. Lyon}
\address{Institute of Artificial Intelligence, Technische Universit\"at Dresden, N\"othnitzer Stra\ss e 46, 01187 Dresden, Germany}
\email{timothy\_stephen.lyon@tu-dresden.de}
\urladdr{https://sites.google.com/view/timlyon}
\genaddr{ORCID}{0000-0003-3214-0828}


\begin{abstract}
We introduce intuitionistic Grzegorczyk logic $\igrz$, an intuitionistic counterpart of Grzegorczyk's modal logic $\grz$. It is interpreted over the bi-relational frames of intuitionistic G\"odel--L\"ob logic, with the modalities read through the reflexive closure of the modal relation. We then introduce the formalism of non-wellfounded and cyclic nested sequents and use it to give calculi for $\grz$ and $\igrz$ in a uniform manner. To our knowledge, these are the first non-wellfounded and cyclic calculi based on nested sequents. Our main contributions solve the two central problems linking cyclic and non-wellfounded proofs: \emph{unraveling}, which transforms cyclic proofs into non-wellfounded ones, and \emph{cycle recognition}, which extracts cyclic proofs from non-wellfounded ones. Although these transformations are well understood for Gentzen sequents, they have received less attention for more expressive sequent formalisms and become more challenging in the nested sequent setting. For unraveling, we show that the loops of cyclic proofs are homomorphisms of nested sequents along which derivations can be lifted rule by rule. This yields a syntactic transformation of cyclic proofs into non-wellfounded proofs, from which the soundness of the cyclic calculi follows. For cycle recognition, we prove an infinite path lemma via Kruskal's tree theorem, which guarantees that loops arise along proof-search, so that search-based non-wellfounded proofs can be pruned to cyclic proofs. To our knowledge, this is the first use of Kruskal's tree theorem for cycle recognition. Combined with a proof-search game with an open winning condition, the lemma also yields cut-free completeness of our calculi.
\end{abstract}

\maketitle

\section{Introduction}\label{sec:intro}

Provability logics study the modal principles governing formal provability. The most prominent among them is G\"odel--L\"ob logic $\gl$, which Solovay showed to be the logic of provability in Peano arithmetic~\cite{Sol76}. A close relative is Grzegorczyk logic $\grz$~\cite{Grz67}, the modal logic of reflexive partial orders without infinite strictly ascending chains~\cite{Boo93}. Grzegorczyk logic is a distinguished modal logic: it is the largest normal modal companion of intuitionistic propositional logic, a result due to Blok and Esakia~\cite[Corollary~9.64]{ChaZak97}, and it embeds into $\gl$ via the translation that replaces each subformula $\Box A$ by $A \land \Box A$~\cite{Boo93}. Both $\grz$ and $\gl$ are characterized by frame conditions that are not first-order definable, namely converse well-foundedness and its reflexive variant. Consequently, a proof-theoretic characterization of $\grz$ requires a generalized notion of proof, namely, \emph{non-wellfounded} and \emph{cyclic} proofs~\cite{BruLan08,BroSim11,Sha14,SavSha21}. Notably, Savateev and Shamkanov developed a non-wellfounded sequent calculus for $\grz$ that admits syntactic cut-elimination and Lyndon interpolation~\cite{SavSha21}.

\emph{Intuitionistic modal logics (IMLs)} combine modal and constructive reasoning. The logic $\ik$ and its extensions, due to Fischer Servi~\cite{Fis84} and Plotkin and Stirling~\cite{PloSti86}, are among the most prominent; see Simpson~\cite{Sim94} for a discussion. These logics interpret modalities within an intuitionistic meta-theory, are characterized by bi-relational models, and possess a rich proof theory in various sequent formalisms~\cite{KuzStr19,Lyo25,MarStr14,Sim94}. 

Intuitionistic provability logics have mostly been studied in the box-only setting, e.g., the logic $\mathsf{iGL}$~\cite{Iem18,GieIem21,Gie22}. Recently, Das, van der Giessen, and Marin introduced intuitionistic G\"odel--L\"ob logic $\igl$~\cite{DasGieMar24}. They define $\igl$ proof-theoretically, by restricting a non-wellfounded labeled calculus for $\gl$ to single succedents, as Gentzen had originally done to recover intuitionistic from classical logic in the sequent calculus. They then showed that $\igl$ is the logic of the bi-relational models in which the composition of the intuitionistic and modal relations is conversely well-founded. Subsequently, Aguilera and Pacheco introduced a cyclic version of the calculus for $\igl$ and established its completeness using the determinacy of open games~\cite{AguPac25}.

In this paper, we introduce \emph{intuitionistic Grzegorczyk logic} $\igrz$, an intuitionistic counterpart of $\grz$ in the same spirit. Semantically, $\igrz$ is interpreted over precisely the frames of $\igl$, but with the modalities read through the reflexive closure of the modal relation. This mirrors the classical fact that the frames of $\grz$ are the reflexive closures of the frames of $\gl$. We show that $\igrz$ contains $\isfour$ and the Grzegorczyk axiom, and that it collapses to $\grz$ when the intuitionistic relation is required to be symmetric, just as intuitionistic propositional logic collapses to classical logic. We also show that $\igrz$ embeds into $\igl$ via the intuitionistic analogue of the translation $\Box A \mapsto A \land \Box A$. Following the strategy of Das et al. and of Aguilera and Pacheco, we then provide non-wellfounded and cyclic proof systems that define $\igrz$, in the sense that they are sound and complete with respect to its semantics.

To capture $\igrz$ proof-theoretically, we define non-wellfounded and cyclic proofs over nested sequents, which yields, to the best of our knowledge, the first non-wellfounded and cyclic nested sequent calculi. Nested sequents are trees of Gentzen sequnts, introduced independently by Kashima~\cite{Kas94tense} and Bull~\cite{Bul92} and brought to prominence by Brünnler~\cite{Bru09} and Poggiolesi~\cite{Pog09}. Their additional structure allows them to capture large classes of logics uniformly and in a cut-free manner. Unlike labeled sequents, which encode arbitrary graphs via explicit relational atoms, nested sequents avoid this bureaucracy and yield more economical proofs~\cite{LyoOst26}. As we will see, their tree shape also makes them amenable to applications of Kruskal's tree theorem~\cite{Kru60}. We note that non-wellfounded and cyclic multisequent systems have been employed for other logics, e.g., hypersequents, linear nested sequents, and labeled sequents~\cite{AguPac25,DasGir23,DasGieMar24,LyoZen26,Roo24}; see~\cite{LyoZen26} for an overview.

As recently emphasized in the setting of linear nested sequents~\cite{LyoZen26}, two problems are central to non-wellfounded and cyclic multisequent calculi. \emph{Unraveling} is the transformation of cyclic proofs into non-wellfounded proofs, and \emph{cycle recognition} is the extraction of cyclic proofs from non-wellfounded ones. For Gentzen sequents, both transformations are well understood, since repetitions recur verbatim along branches. In multisequent calculi, however, structures grow along branches, so repetitions must instead be detected as repetitive growth patterns, which makes both problems more difficult. Accordingly, a cycle relates a \emph{companion} to a \emph{bud} that need not be identical to it, and a structure-preserving map, called a \emph{loop}, must witness that the bud repeats the companion while making progress. The core contributions of this paper address both problems for cyclic nested sequents.
\begin{itemize}
\item \emph{Unraveling.} We show that loops are homomorphisms of nested sequents along which derivations can be lifted rule by rule (Lemma~\ref{lem:lifting}). Iterating this lifting transforms every cyclic proof into a non-wellfounded proof (Theorem~\ref{thm:unraveling}). Progress along the resulting infinite branches is established by an argument on the order in which components are created. In contrast to the linear setting~\cite{LyoZen26}, no shifting of rule applications is required. As a consequence, the soundness of cyclic proofs reduces to that of non-wellfounded proofs, which follows by infinite descent.
\item \emph{Cycle recognition.} We prove an \emph{infinite path lemma} (Theorem~\ref{thm:infinite-path}): every branch of proof-search whose limit contains an infinite path of nestings contains a loop. Its proof combines an intricate case analysis on the positions at which output formulae are deleted in conjunction with Kruskal's tree theorem~\cite{Kru60}; to our knowledge, this is the first use of Kruskal's tree theorem for cycle recognition. The lemma allows (search-based) non-wellfounded proofs to be pruned to cyclic proofs (Theorem~\ref{thm:cycle-recognition}), and it also secures the converse well-foundedness of the counter-models extracted from failed proof-search.
\end{itemize}
Combining the infinite path lemma with a proof-search game in which the winning condition of the proving player is open, we obtain cut-free completeness of the cyclic calculi by the Gale--Stewart theorem~\cite{GalSte53}. Via unraveling, we obtain the completeness of the non-wellfounded calculi as well. Altogether, validity, non-wellfounded provability, and cyclic provability coincide for both $\grz$ and $\igrz$ (Theorem~\ref{thm:characterization}). Our notion of loop, which is more liberal than that of Aguilera and Pacheco~\cite{AguPac25}, is tailored to both directions: it requires progress to be preserved only by components created before a designated progress component, which is liberal enough for cycle recognition and strict enough for unraveling. As a by-product, we recover the decidability and the finite model property of $\grz$, since proof-search in the classical calculus terminates.

For $\igrz$, proof-search need not terminate, and our final contributions instead exploit the relationship between $\igrz$ and $\igl$ established in Section~\ref{sec:prelims}. Via the translation $\gtr{(\cdot)}$, the recent result that $\igl$ has the finite model property (FMP) and is decidable~\cite{Fer26} transfers to $\igrz$ (Theorem~\ref{thm:igrz-decidable}). Moreover, since $\igrz$ is interpreted over the frames of $\igl$ through the reflexive closure of the modal relation, the argument of Almeida, Bezhanishvili, and Lemal that $\ik$, $\isfour$, and $\igl$ lack the Craig interpolation property~\cite{AlmBezLem26} applies to $\igrz$ as well (Theorem~\ref{thm:igrz-no-cip}). Hence, $\igrz$ also lacks the Lyndon and uniform interpolation properties, in contrast to $\grz$, which has Lyndon interpolation~\cite{SavSha21}.

The paper is organized as follows. In Section~\ref{sec:prelims}, we define the language and the bi-relational semantics of $\grz$ and $\igrz$ and establish basic properties of $\igrz$. In Section~\ref{sec:systems}, we introduce our nested sequent calculi together with their non-wellfounded and cyclic proofs. Section~\ref{sec:soundness} establishes the soundness of non-wellfounded proofs, and Section~\ref{subsec:unraveling} unravels cyclic proofs into non-wellfounded ones, from which the soundness of cyclic proofs follows. Section~\ref{sec:completeness} establishes completeness via a proof-search game and the infinite path lemma, and derives cycle recognition. Section~\ref{subsec:consequences} derives the characterization theorem and its consequences, namely cut-admissibility, decidability and the FMP, and the failure of Craig interpolation. We conclude and discuss future work in Section~\ref{sec:conclusion}.

\section{Logical Preliminaries}\label{sec:prelims}

We let $\atm := \set{p, q, r, \ldots}$ be a denumerable set of \emph{atoms} and define the language $\lang$ via the following grammar in BNF:
\[
A ::= p \mid \bot \mid A \lor A \mid A \land A \mid A \iimp A \mid \dia A \mid \Box A
\]
where $p$ ranges over the set $\atm$ of atoms. We use $A$, $B$, $C$, $\ldots$ to denote formulae in $\lang$ and define $\inot A := A \iimp \bot$ and $A \leftrightarrow B := (A \iimp B) \land (B \iimp A)$. 
The set $\sufo(A)$ of \emph{subformulae} of $A$ is defined as usual; $B$ is a \emph{subformula} of $A$ \iffi $B \in \sufo(A)$. For $n \in \mathbb{N}$, we let $[n] := \set{1, \ldots, n}$.

Formulae are interpreted over \emph{bi-relational frames} and \emph{models} (cf.~\cite{DasGieMar24,Fis84,PloSti86,Sim94}), which we refer to as \emph{frames} and \emph{models} for simplicity. The frames we employ are exactly those used to interpret intuitionistic Gödel--Löb logic $\igl$~\cite{DasGieMar24,AguPac25}. That is, the modal relation is transitive and its composition with the intuitionistic relation is conversely well-founded.

\begin{definition}[Frame]\label{def:frame} A \emph{frame} is a tuple $\F = (\W, \leq, \R)$ such that:
\begin{itemize}

\item $\W$ is a non-empty set of \emph{worlds} $w, u, v, \ldots$;

\item the \emph{intuitionistic relation} $\leq \ \subseteq \W \times \W$ is a pre-order;

\item the \emph{modal relation} $\R \subseteq \W \times \W$ is transitive;

\item the following conditions are satisfied:

\begin{enumerate}[leftmargin=3.2em, labelwidth=2.6em, labelsep=0.6em, align=left]

\item[(T)] $(\leq ; \R)$ is conversely well-founded, that is, there are no infinite paths of the form $x_{1} \leq y_{1} \R x_{2} \leq y_{2} \R x_{3} \leq \ldots$;

\item[(F1)] for all $w, w', v \in \W$, if $w \leq w'$ and $w \R v$, then there exists a $v' \in \W$ such that $w' \R v'$ and $v \leq v'$;

\item[(F2)] for all $w, v, v' \in \W$, if $w \R v$ and $v \leq v'$, then there exists a $w' \in \W$ such that $w \leq w'$ and $w' \R v'$.

\end{enumerate}
\end{itemize}
We call $\F$ \emph{classical} \iffi $\leq$ is symmetric, i.e., an equivalence relation on $\W$. For a frame $\F = (\W, \leq, \R)$, we define the \emph{reflexive closure} of $\R$ to be the relation $\Rr := \R \cup \set{(w,w) \mid w \in \W}$.
\end{definition}

\begin{figure}[t]

\begin{tikzpicture}[>=stealth, every node/.style={inner sep=1pt}]
        \node (w) at (0,-2) {$w$};
        \node (w2) at (0,0) {$w'$};
        \node (v) at (2,-2) {$v$};
        \node (v2) at (2,0) {$v'$};
        \draw[->] (w) -- (w2) node[midway,left] {$\leq$};
        \draw[->] (w) -- (v) node[midway,below] {$\R$};
        \draw[dotted,->] (v) -- (v2) node[midway,right] {$\leq$};
        \draw[dotted,->] (w2) -- (v2) node[midway,above] {$\R$};
        \node at (1,-1) {(F1)};
    \end{tikzpicture}
\hspace{0.8cm}
\begin{tikzpicture}[>=stealth, every node/.style={inner sep=1pt}]
        \node (w) at (0,-2) {$w$};
        \node (w2) at (0,0) {$w'$};
        \node (v) at (2,-2) {$v$};
        \node (v2) at (2,0) {$v'$};
        \draw[dotted,->] (w) -- (w2) node[midway,left] {$\leq$};
        \draw[->] (w) -- (v) node[midway,below] {$\R$};
        \draw[->] (v) -- (v2) node[midway,right] {$\leq$};
        \draw[dotted,->] (w2) -- (v2) node[midway,above] {$\R$};
        \node at (1,-1) {(F2)};
\end{tikzpicture}
    
\caption{Diagrams for the (F1) and (F2) conditions. Solid arrows depict the given relations (universally quantified worlds), and dotted arrows depict the relations whose existence is implied (existentially quantified worlds).\label{fig:confluences}}
\end{figure}
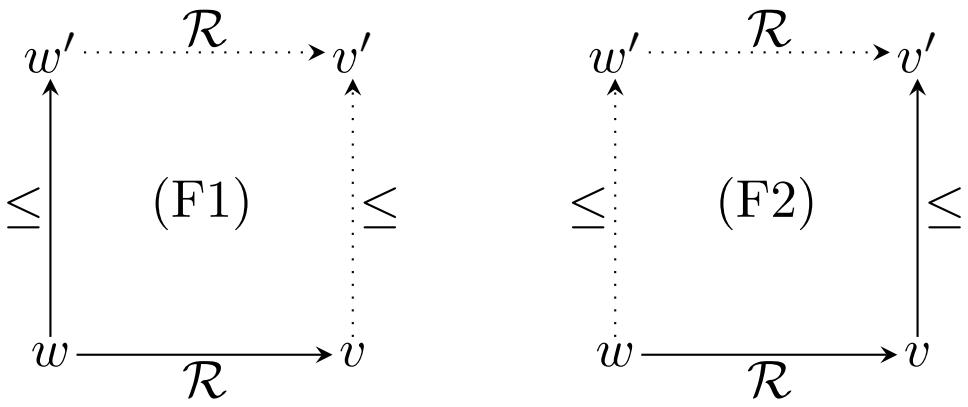

The frame conditions of Definition~\ref{def:frame} are those of $\igl$-frames~\cite{DasGieMar24}. Classical frames are the bi-relational analogue of intuitionistic Kripke frames whose order is an equivalence relation, which determine classical propositional logic. Correspondingly, imposing symmetry on $\leq$ collapses $\igrz$ to classical Grzegorczyk logic $\grz$ (see Lemma~\ref{lem:collapse} and Proposition~\ref{prop:sanity} below). The simplest classical frames are those in which $\leq$ is the identity relation: there, (F1) and (F2) hold trivially and (T) states that $R$ is conversely well-founded. Since $w \R w$ would yield the infinite path $w \leq w \R w \leq w \R \cdots$, the relation $\R$ is irreflexive in every frame. We think of $\R$ as the \emph{strict} part of the accessibility relation $\Rr$, which is the relation used to interpret modal formulae below.

\begin{definition}[Model]\label{def:model}
A \emph{model} based on a frame $\F = (\W, \leq, \R)$ is a pair $\M = (\F, \V)$ such that $\V : \W \to 2^{\atm}$ is a \emph{valuation function} satisfying the following \emph{monotonicity condition}:
\begin{enumerate}[leftmargin=3.2em, labelwidth=2.6em, labelsep=0.6em, align=left]

\item[(M)] for each $w, u \in \W$, if $w \leq u$, then $\V(w) \subseteq \V(u)$.

\end{enumerate}
We call $\M$ \emph{classical} \iffi its frame is classical.
\end{definition}

\begin{definition}[Semantic clauses]\label{def:semantic-clauses}
Let $\M = (\W, \leq, \R, \V)$ be a model with $w \in \W$. The \emph{satisfaction relation} $\M,w \sat A$ between $w \in \W$ and a formula $A \in \lang$ is inductively defined as follows:
\begin{itemize}

\item $\M,w \sat p$ \iffi $p \in \V(w)$, for $p \in \atm$;

\item $\M,w \nsat \bot$;

\item $\M,w \sat A \lor B$ \iffi $\M,w \sat A$ or $\M,w \sat B$;

\item $\M,w \sat A \land B$ \iffi $\M,w \sat A$ and $\M,w \sat B$;

\item $\M,w \sat A \iimp B$ \iffi for all $u \in \W$, if $w \leq u$ and $\M,u \sat A$, then $\M,u \sat B$;

\item $\M,w \sat \dia A$ \iffi there exists a $u \in \W$ such that $w \Rr u$ and $\M,u \sat A$;

\item $\M,w \sat \Box A$ \iffi for all $u, v \in \W$, if $w \leq u \Rr v$, then $\M,v \sat A$.

\end{itemize}
We write $\M \sat A$ \iffi $\M, w \sat A$ for all $w \in \W$. A formula $A$ is \emph{valid} \iffi $\M \sat A$ for all models $\M$, and $A$ is \emph{classically valid} \iffi $\M \sat A$ for all classical models $\M$. We define \emph{intuitionistic Grzegorczyk logic} and \emph{Grzegorczyk logic} to be the following sets of formulae, respectively:
\[
\igrz := \set{A \in \lang \mid A \text{ is valid}}
\qquad
\grz := \set{A \in \lang \mid A \text{ is classically valid}}.
\]
\end{definition}

Every model is a model of $\igl$ in the sense of~\cite{DasGieMar24}, and the clauses above differ from those for $\igl$ only in that the modalities are interpreted relative to $\Rr$ rather than $\R$. Let us now state some elementary facts that will be helpful in the sequel; the proof of each claim is straightforward.

\begin{lemma}\label{lem:basic-facts}
Let $\M = (\W, \leq, \R, \V)$ be a model with frame $\F = (\W, \leq, \R)$, and let $w, u \in \W$. Then:
\begin{enumerate}
\item\label{it:reflexive-closure} $\Rr$ is reflexive and transitive, and satisfies (F1) and (F2);
\item\label{it:persistence} if $w \leq u$ and $\M, w \sat A$, then $\M, u \sat A$;
\item\label{it:unfold-dia} $\M, w \sat \dia A$ \iffi $\M, w \sat A$ or there is a $u \in \W$ such that $w \R u$ and $\M, u \sat A$;
\item\label{it:unfold-box} $\M, w \sat \Box A$ \iffi $\M, w \sat A$ and for all $u, v \in \W$, if $w \leq u  \R v$, then $\M, v \sat A$.
\end{enumerate}
\end{lemma}

Statements (3) and (4) in the above lemma show that each modality splits into a \emph{reflexive} part, concerning the current world, and a \emph{strict} part, concerning $\R$. This decomposition underlies the binary modal rules of our nested systems introduced in Section~\ref{sec:systems}.

In classical models, every formula takes the same truth value at worlds related by $\leq$, and the clauses for implication and box reduce to the usual Kripke clauses relative to $\Rr$.

\begin{lemma}\label{lem:collapse}
If $\M = (\W, \leq, \R, \V)$ is a classical model with $w \in \W$, then:
\begin{enumerate}
\item\label{it:collapse-inv} If $w \leq u$, then $\M, w \sat A$ \iffi $\M, u \sat A$;
\item\label{it:collapse-imp} $\M, w \sat A \iimp B$ \iffi $\M, w \nsat A$ or $\M, w \sat B$;
\item\label{it:collapse-box} $\M, w \sat \Box A$ \iffi $\M, v \sat A$ for all $v \in \W$ such that $w \Rr v$.
\end{enumerate}
\end{lemma}

In particular, in a classical model, an output formula refuted at a world remains refuted at every world above it in the intuitionistic order. This is the semantic reason why the classical calculus of Section~\ref{sec:systems}, unlike the intuitionistic one, need not delete output formulae when moving along $\leq$.

Our definitions are justified by the following observations, which identify $\grz$ with Grzegorczyk's logic, place $\igrz$ above the intuitionistic modal logic $\isfour$ of~\cite{Sim94}, and show that $\igrz$ stands to $\igl$ as $\grz$ stands to $\gl$. For the latter, we adapt the well-known translation of $\grz$ into $\gl$, which replaces each subformula $\Box A$ by $A \land \Box A$~\cite{Boo93}. Since $\dia$ is not definable from $\Box$ intuitionistically, we add the dual clause for $\dia$: the translation $\gtr{(\cdot)}$ commutes with atoms, $\bot$, and the propositional connectives, and is such that $\gtr{(\Box A)} := \gtr{A} \land \Box \gtr{A}$ and $\gtr{(\dia A)} := \gtr{A} \lor \dia \gtr{A}$. We let $\gl$ denote the set of formulae valid on all transitive and conversely well-founded Kripke frames, and let $\igl$ denote the logic of~\cite{DasGieMar24}, that is, the set of formulae valid on all frames when the modalities are interpreted relative to $\R$.

\begin{proposition}\label{prop:sanity}
The following hold:
\begin{enumerate}

\item\label{it:grz} $A \in \grz$ \iffi $A$ is valid on every reflexive, transitive, and antisymmetric Kripke frame without infinite strictly ascending chains, i.e., $\grz$ is Grzegorczyk logic;

\item\label{it:grzax} $\igrz$ contains the axioms of $\isfour$ and $\grzax := \Box(\Box(p \iimp \Box p) \iimp p) \iimp p$ (the \emph{Grzegorczyk axiom}), and is closed under modus ponens and necessitation;

\item\label{it:translation} $A \in \igrz$ \iffi $\gtr{A} \in \igl$, and $A \in \grz$ \iffi $\gtr{A} \in \gl$.
\end{enumerate}
\end{proposition}

\begin{proof} We prove each claim in turn.

\ref{it:grz}. Let $\F = (\W, \leq, \R)$ be a classical frame. Then, $\Rr$ is reflexive and transitive, it is antisymmetric since $w \R v \R w$ would imply $w \R w$, contradicting the irreflexivity of $\R$, and it contains no infinite strictly ascending chain since such a chain would be an infinite $\R$-path, contradicting (T). Conversely, if $\mathcal{S}$ is a reflexive, transitive, and antisymmetric relation on $\W$ without infinite strictly ascending chains, then $\R := \mathcal{S} \setminus \set{(w,w) \mid w \in \W}$ is transitive (by antisymmetry) and conversely well-founded, so $(\W, \mathrm{id}_{\W}, \R)$ is a classical frame with $\Rr = \mathcal{S}$. By Lemma~\ref{lem:collapse}, satisfaction in a classical model $(\W, \leq, \R, \V)$ coincides with satisfaction in the Kripke model $(\W, \Rr, \V)$, which proves the stated equivalence. That $\grz$ is Grzegorczyk logic then follows from the well-known completeness of Grzegorczyk logic with respect to finite partial orders and its soundness with respect to the above class of frames~\cite{Boo93}.

\ref{it:grzax}. The axioms of $\ik$ are valid on all bi-relational frames whose modal relation satisfies (F1) and (F2)~\cite{Sim94}, which is the case for $\Rr$ by Lemma~\ref{lem:basic-facts}\ref{it:reflexive-closure}. The axioms $\Box A \iimp A$, $A \iimp \dia A$, $\Box A \iimp \Box \Box A$, and $\dia \dia A \iimp \dia A$ are valid since $\Rr$ is reflexive and transitive and satisfies (F2). Closure under modus ponens and necessitation is immediate. 

For $\grzax$, let $B := \Box(A \iimp \Box A) \iimp A$ and suppose, towards a contradiction, that $\M, w_{0} \sat \Box B$ and $\M, w_{0} \nsat A$ for some world $w_{0}$ of a model $\M$. We construct worlds $w_{1}, w_{2}, \ldots$ and $y_{0}, y_{1}, \ldots$ such that, for each $i \in \mathbb{N}$, $\M, w_{i} \sat \Box B$, $\M, w_{i} \nsat A$, and $w_{i} \leq y_{i} \R w_{i+1}$, contradicting (T). Given $w_{i}$, we have $\M, w_{i} \sat B$ since $w_{i} \Rr w_{i}$, and so $\M, w_{i} \nsat \Box(A \iimp \Box A)$ as $\M, w_{i} \nsat A$. Hence, there are $u, v, v', u'$ and $w_{i+1}$ such that $w_{i} \leq u \Rr v \leq v' \leq u' \Rr w_{i+1}$, $\M, v' \sat A$, and $\M, w_{i+1} \nsat A$. As $\M, u' \sat A$ by Lemma~\ref{lem:basic-facts}\ref{it:persistence}, we have $w_{i+1} \neq u'$, and thus $u' \R w_{i+1}$. Applying (F2) for $\Rr$ to $u \Rr v \leq u'$ yields a $y_{i}$ such that $u \leq y_{i} \Rr u'$, from which $w_{i} \leq y_{i} \R w_{i+1}$ follows by the transitivity of $\leq$ and $\R$. Finally, $\M, w_{i+1} \sat \Box B$: if $w_{i+1} \leq x \Rr z$, then (F2) for $\R$ yields a $y'$ with $y_{i} \leq y' \R x$, whence $w_{i} \leq y' \Rr z$ and $\M, z \sat B$ by $\M, w_{i} \sat \Box B$.

\ref{it:translation}. Since frames in our sense are exactly the frames of $\igl$, it suffices to show that $\M, w \sat A$ \iffi $\M, w \sat^{\igl} \gtr{A}$ for every model $\M$ and world $w$, where $\sat^{\igl}$ denotes satisfaction with the modalities interpreted relative to $\R$. This follows by induction on $A$, using Lemma~\ref{lem:basic-facts}\ref{it:unfold-dia},\ref{it:unfold-box} in the modal cases. For the classical claim, observe that the analogue of Lemma~\ref{lem:collapse} for $\sat^{\igl}$ holds with the same proof, using (F1) for $\R$ in place of $\Rr$. Hence, on a classical model, $\sat^{\igl}$ coincides with Kripke satisfaction relative to $\R$, which is transitive and, by (T), conversely well-founded. As every transitive and conversely well-founded Kripke frame $(\W, \R)$ arises from the classical frame $(\W, \mathrm{id}_{\W}, \R)$, we obtain that $A \in \grz$ \iffi $\gtr{A} \in \gl$.
\end{proof}

Proposition~\ref{prop:sanity} and its proof show that $\gl$, $\grz$, $\igl$, and $\igrz$ are all determined by the frames of Definition~\ref{def:frame}. Interpreting the modalities relative to $\R$ or to $\Rr$ separates $\gl$ and $\igl$ from $\grz$ and $\igrz$. Imposing symmetry on $\leq$ separates the classical logics from the intuitionistic ones, just as classical propositional logic is the logic of intuitionistic Kripke frames whose order is an equivalence relation. Our calculi reflect both distinctions. The reflexive premises of the modal rules account for the passage from $\R$ to $\Rr$.

\section{Cyclic and Non-Wellfounded Nested Systems}\label{sec:systems}

In this section, we introduce nested sequent calculi for $\grz$ and $\igrz$ in a uniform manner. The calculi differ only in the output rules for implication and box, which, in the intuitionistic case, delete all other output formulae in the style of Maehara~\cite{KuzStr19}. Following Das et al.~\cite{DasGieMar24}, each calculus gives rise to two notions of proof: non-wellfounded proofs, whose infinite branches are subject to a progress condition, and cyclic proofs, which are finite derivations whose non-axiomatic leaves loop back to earlier sequents. Our notation for nested sequents follows~\cite{KuzStr19}.

\subsection{Nested Sequents}\label{subsec:nested-sequents}

A \emph{polarized formula} is an expression of the form $A^{\pol}$, where $A \in \lang$ and $\pol \in \set{\inp,\outp}$. Polarized formulae of the form $A^{\inp}$ and $A^{\outp}$ are called \emph{input formulae} and \emph{output formulae}, respectively. We omit parentheses when writing polarized formulae; e.g., $A \land B^{\inp}$ denotes $(A \land B)^{\inp}$.

A \emph{Gentzen sequent} is a finite set of polarized formulae; we use $\Gamma$, $\Delta$, $\Sigma$, $\ldots$ to denote Gentzen sequents. For a Gentzen sequent $\Gamma$, we let $\Gamma^{\pol} := \set{A \mid A^{\pol} \in \Gamma}$ for $\pol \in \set{\inp,\outp}$. In contrast to other settings (e.g.,~\cite{Lyo26}), where Gentzen sequents are multisets, we work with sets, as this builds contraction into the cumulative rules below and simplifies our notion of cyclicity.

A \emph{nested sequent} $\ns$ is either a Gentzen sequent, or a sequence of the form $\Gamma, [\ns_{1}], \ldots, [\ns_{n}]$ such that $\Gamma$ is a Gentzen sequent and $\ns_{1}, \ldots, \ns_{n}$ are nested sequents. We use $\ns$, $\nsii$, $\nsiii$, $\ldots$ to denote nested sequents and call $[\ns_{i}]$ a \emph{nesting}. The Gentzen sequents occurring in a nested sequent are called its \emph{components}.

We use finite sequences of natural numbers to name the components of nested sequents, which allows us to refer to components directly and to track them along branches of derivations. We refer to the elements of $\names$ as \emph{names} and use $\namei$, $\nameii$, $\nameiii$, $\ldots$ to denote them. We write $\rt$ for the empty sequence and $\namei.\nameii$ for the concatenation of $\namei, \nameii \in \names$; in particular, $\namei.i$ extends $\namei$ by $i \in \mathbb{N}$. For a nested sequent $\ns$ and a name $\namei \in \names$, we recursively define the \emph{naming function} $\nfunc{\namei}(\ns)$ as follows:
\[
\nfunc{\namei}(\ns) \;:=\;
\begin{cases}
\set{(\namei, \Gamma)}
  & \text{if } \ns = \Gamma;\\[4pt]
\set{(\namei, \Gamma)} \cup \bigcup_{i \in [n]} \nfunc{\namei.i}(\ns_{i})
  & \text{if } \ns = \Gamma, [\ns_{1}], \ldots, [\ns_{n}].
\end{cases}
\]
We call $\nfunc{\rt}(\ns)$ the \emph{naming} of $\ns$ and say that $\namei$ \emph{names} a component $\Delta$ \iffi $(\namei, \Delta) \in \nfunc{\rt}(\ns)$. Thus, the root of $\ns$ is named $\rt$, and the $i$th nesting of the component named $\namei$ is named $\namei.i$. We refer to the component named $\namei$ as the \emph{$\namei$-component}, or simply as $\namei$. A nested sequent encodes a tree of Gentzen sequents, which we make explicit as follows.

\begin{definition}[Seq-Tree]\label{def:seq-tree}
Let $\ns$ be a nested sequent. Its \emph{seq-tree} $\tr{\ns} = (V_{\ns}, \chd_{\ns}, L_{\ns})$ is defined as follows:
\begin{itemize}
\item $V_{\ns} := \set{\namei \in \names \mid (\namei, \Delta) \in \nfunc{\rt}(\ns) \text{ for some } \Delta}$;
\item ${\chd_{\ns}} := \set{(\namei, \namei.i) \mid \namei, \namei.i \in V_{\ns}}$;
\item $L_{\ns} := \nfunc{\rt}(\ns)$, viewed as a function from $V_{\ns}$ to Gentzen sequents.
\end{itemize}
\end{definition}

We identify a nested sequent with its seq-tree, write $L_{\ns}(\namei) = \Gamma$ \iffi $(\namei,\Gamma) \in L_{\ns}$, and omit the subscript $\ns$ when it is clear from the context. We apply standard terminology for trees, e.g., root, leaf, ancestor, etc.(see~\cite[Chapter~11]{Ros19}). 

For $\namei, \nameii \in V_{\ns}$, we write $\namei \rch_{\ns} \nameii$ and say that $\nameii$ is \emph{reachable} from $\namei$ \iffi there exist $\namei_{0}, \ldots, \namei_{n} \in V_{\ns}$ with $n \geq 0$ such that $\namei = \namei_{0} \chd_{\ns} \namei_{1} \chd_{\ns} \cdots \chd_{\ns} \namei_{n} = \nameii$; if this holds with $n \geq 1$, then we write $\namei \rchs_{\ns} \nameii$ and say that $\nameii$ is \emph{strictly reachable} from $\namei$. Thus, $\rch_{\ns}$ is the reflexive and transitive closure of $\chd_{\ns}$, and $\rchs_{\ns}$ its transitive closure. In terms of names, $\namei \rch_{\ns} \nameii$ holds \iffi $\namei$ is a prefix of $\nameii$, and $\namei \rchs_{\ns} \nameii$ \iffi $\namei$ is a proper prefix of $\nameii$. We let $\sufo(\ns)$ be the set of all subformulae of formulae occurring in $\ns$.

A \emph{context} is a nested sequent with holes, where a \emph{hole} $\sbl\cdot\sbr$ takes the place of a polarized formula. Substituting nested sequents $\nsii_{1}, \ldots, \nsii_{n}$ for the holes of a context $\ns\sbl\cdot\sbr \ldots \sbl\cdot\sbr$ yields the nested sequent $\ns\sbl\nsii_{1}\sbr \ldots \sbl\nsii_{n}\sbr$, where substituting the empty set $\emptyset$ removes the hole. We write $\ns\sbl\nsii_{1}\sbr_{\namei_{1}} \ldots \sbl\nsii_{n}\sbr_{\namei_{n}}$ to indicate that the hole filled with $\nsii_{i}$ occurs in the component named $\namei_{i}$, where we allow $\namei_{i} = \namei_{j}$ for $i \neq j$. When a nested sequent $\nsii$ is substituted for a hole occurring in the $\namei$-component, the formulae of the root of $\nsii$ are added to the $\namei$-component and the nestings of $\nsii$ are appended, in order, after the nestings already present in the $\namei$-component. This convention ensures that substitution never changes the names of existing components: if the $\namei$-component has $k$ nestings, then the first nesting appended to it is named $\namei.(k+1)$.

For instance, if $\ns\sbl\cdot\sbr = A^{\inp}, [\sbl\cdot\sbr, B^{\outp}]$, then $\ns\sbl C^{\inp}, [D^{\outp}]\sbr = A^{\inp}, [C^{\inp}, B^{\outp}, [D^{\outp}]]$, whose components are named $\rt$, $1$, and $1.1$. We let $\ns^{\down}\sbl\cdot\sbr \ldots \sbl\cdot\sbr$ denote the context obtained from $\ns\sbl\cdot\sbr \ldots \sbl\cdot\sbr$ by deleting all output formulae from all components, and for $\ast \in \set{\mc,\mi}$ we define
\[
\ns^{\mc}\sbl\cdot\sbr \ldots \sbl\cdot\sbr := \ns\sbl\cdot\sbr \ldots \sbl\cdot\sbr
\qquad\qquad
\ns^{\mi}\sbl\cdot\sbr \ldots \sbl\cdot\sbr := \ns^{\down}\sbl\cdot\sbr \ldots \sbl\cdot\sbr.
\]
The parameter $\ast$ will distinguish the classical calculus (when $\ast = \mc$) from the intuitionistic one (when $\ast = \mi$).

Nested sequents are interpreted over models by mapping their components to worlds. Crucially, nestings are interpreted by the \emph{strict} relation $\R$, whereas formulae are evaluated according to Definition~\ref{def:semantic-clauses}, i.e., relative to the reflexive closure $\Rr$.

\begin{definition}[Interpretation of Nested Sequents]\label{def:sequent-semantics}
Let $\ns$ be a nested sequent with seq-tree $\tr{\ns} = (V, \chd, L)$ and let $\M = (\W, \leq, \R, \V)$ be a model. An \emph{$\M$-interpretation} is a function $\mint{\cdot} : V \to \W$. We say that $\mint{\cdot}$ \emph{refutes} $\ns$ on $\M$ \iffi the following three conditions hold:
\begin{enumerate}
\item for all $\namei, \nameii \in V$, if $\namei \chd \nameii$, then $\mint{\namei} \R \mint{\nameii}$;
\item for all $\namei \in V$ and $A^{\inp} \in L(\namei)$, $\M, \mint{\namei} \sat A$;
\item for all $\namei \in V$ and $A^{\outp} \in L(\namei)$, $\M, \mint{\namei} \nsat A$.
\end{enumerate}
We say that $\ns$ is \emph{valid} (\emph{classically valid}) \iffi no $\M$-interpretation refutes $\ns$ on any model (classical model, resp.) $\M$.
\end{definition}

Thus, the input and output formulae of each component are evaluated \emph{pointwise}, at the world assigned to that component, as in~\cite{DasGieMar24,Lyo25}. This should not be confused with the stronger requirement that the intuitionistic implication $\bigwedge \Gamma^{\inp} \iimp \bigvee \Gamma^{\outp}$ fail at that world. Under that reading the propagation rules below would be unsound for nested sequents with several components. For instance, the provable nested sequent $\Box q^{\inp}, [q^{\outp}]$ would be refuted under that reading. Take worlds $w \leq u$ and $w \R v$ such that $\Box q$ fails at $w$ but holds at $u$, and $q$ fails at $v$. Then, $\Box q \iimp \bot$ fails at $w$, since $u \geq w$ satisfies $\Box q$, and $\top \iimp q$ fails at $v$.

As usual, the empty conjunction is $\top := \bot \iimp \bot$ and the empty disjunction is $\bot$. A formula $A$ is valid (classically valid) \iffi the nested sequent $A^{\outp}$, consisting of a single component, is valid (classically valid, resp.).

\subsection{Nested Sequent Calculi}\label{subsec:calculi}

The rules of our calculi are displayed in Figure~\ref{fig:calc}. The \emph{initial rules} $\id$ and $\botl$ generate the axioms of our calculi. All remaining rules are \emph{cumulative}, that is, their principal formula is retained in the premises. The rules $\boxl$ and $\diar$ are \emph{propagation rules} (cf.~\cite{Fit72,Lyo26}), which (bottom-up) propagate a formula from the $\namei$-component to a $\nameii$-component that is reachable from $\namei$, where $\nameii = \namei$ is permitted. Reachability, rather than the child relation, is used because $\Rr$ is reflexive and transitive.

The rules $\dial$ and $\boxr_{\ast}$ have two premises, which we call the \emph{reflexive premise} (left) and the \emph{strict premise} (right), as suggested by Lemma~\ref{lem:basic-facts}\ref{it:unfold-dia},\ref{it:unfold-box}. For $\dial$, the reflexive premise accounts for the case where $A$ is satisfied at the current world, and the strict premise for the case where $A$ is satisfied at a strict $\R$-successor. Similarly, for $\boxr_{\ast}$, the reflexive premise accounts for the case where $A$ is refuted at the current world, and the strict premise for the case where $A$ is refuted at a strict $(\leq;\R)$-successor. The strict premise adds a new nesting to the component containing the principal formula. By our convention on substitution, if this component is named $\namei$ and has $k$ children, then the new component is named $\namei.(k+1)$.

\begin{figure}[t]
\small
\begin{center}
\begin{tabular}{c c}
\AxiomC{$\phantom{\ns\sbl}$}
\RightLabel{$\id$}
\UnaryInfC{$\ns\sbl p^{\inp}, p^{\outp} \sbr$}
\DisplayProof
&
\AxiomC{$\phantom{\ns\sbl}$}
\RightLabel{$\botl$}
\UnaryInfC{$\ns\sbl \bot^{\inp} \sbr$}
\DisplayProof
\end{tabular}
\end{center}
\smallskip
\begin{center}
\begin{tabular}{c c}
\AxiomC{$\ns\sbl A \lor B^{\inp}, A^{\inp} \sbr$}
\AxiomC{$\ns\sbl A \lor B^{\inp}, B^{\inp} \sbr$}
\RightLabel{$\disl$}
\BinaryInfC{$\ns\sbl A \lor B^{\inp} \sbr$}
\DisplayProof
&
\AxiomC{$\ns\sbl A \lor B^{\outp}, A^{\outp}, B^{\outp} \sbr$}
\RightLabel{$\disr$}
\UnaryInfC{$\ns\sbl A \lor B^{\outp} \sbr$}
\DisplayProof
\end{tabular}
\end{center}
\smallskip
\begin{center}
\begin{tabular}{c c}
\AxiomC{$\ns\sbl A \land B^{\inp}, A^{\inp}, B^{\inp} \sbr$}
\RightLabel{$\conl$}
\UnaryInfC{$\ns\sbl A \land B^{\inp} \sbr$}
\DisplayProof
&
\AxiomC{$\ns\sbl A \land B^{\outp}, A^{\outp} \sbr$}
\AxiomC{$\ns\sbl A \land B^{\outp}, B^{\outp} \sbr$}
\RightLabel{$\conr$}
\BinaryInfC{$\ns\sbl A \land B^{\outp} \sbr$}
\DisplayProof
\end{tabular}
\end{center}
\smallskip
\begin{center}
\begin{tabular}{c c}
\AxiomC{$\ns\sbl A \iimp B^{\inp}, A^{\outp} \sbr$}
\AxiomC{$\ns\sbl A \iimp B^{\inp}, B^{\inp} \sbr$}
\RightLabel{$\iimpl$}
\BinaryInfC{$\ns\sbl A \iimp B^{\inp} \sbr$}
\DisplayProof
&
\AxiomC{$\ns^{\ast}\sbl A \iimp B^{\outp}, A^{\inp}, B^{\outp} \sbr$}
\RightLabel{$\iimpr_{\ast}$}
\UnaryInfC{$\ns\sbl A \iimp B^{\outp} \sbr$}
\DisplayProof
\end{tabular}
\end{center}
\smallskip
\begin{center}
\begin{tabular}{c c}
\AxiomC{$\ns\sbl \Box A^{\inp} \sbr_{\namei} \sbl A^{\inp} \sbr_{\nameii}$}
\RightLabel{$\boxl{}^{\dag}$}
\UnaryInfC{$\ns\sbl \Box A^{\inp} \sbr_{\namei} \sbl \emptyset \sbr_{\nameii}$}
\DisplayProof
&
\AxiomC{$\ns\sbl \Box A^{\outp}, A^{\outp} \sbr$}
\AxiomC{$\ns^{\ast}\sbl \Box A^{\outp}, [A^{\outp}] \sbr$}
\RightLabel{$\boxr_{\ast}$}
\BinaryInfC{$\ns\sbl \Box A^{\outp} \sbr$}
\DisplayProof
\end{tabular}
\end{center}
\smallskip
\begin{center}
\begin{tabular}{c c}
\AxiomC{$\ns\sbl \dia A^{\inp}, A^{\inp} \sbr$}
\AxiomC{$\ns\sbl \dia A^{\inp}, [A^{\inp}] \sbr$}
\RightLabel{$\dial$}
\BinaryInfC{$\ns\sbl \dia A^{\inp} \sbr$}
\DisplayProof
&
\AxiomC{$\ns\sbl \dia A^{\outp} \sbr_{\namei} \sbl A^{\outp} \sbr_{\nameii}$}
\RightLabel{$\diar{}^{\dag}$}
\UnaryInfC{$\ns\sbl \dia A^{\outp} \sbr_{\namei} \sbl \emptyset \sbr_{\nameii}$}
\DisplayProof
\end{tabular}
\end{center}
\caption{The rules of the nested sequent calculi $\ngrz$ ($\ast = \mc$) and $\nigrz$ ($\ast = \mi$), where $\ns^{\mc} := \ns$ and $\ns^{\mi} := \ns^{\down}$. The side condition $\dag$ stipulates that $\namei \rch \nameii$ (possibly $\nameii = \namei$). In the strict (right) premises of $\dial$ and $\boxr_{\ast}$, the new nesting is appended after the existing nestings of its component, in accordance with the convention of Section~\ref{subsec:nested-sequents}.\label{fig:calc}}
\end{figure}

\begin{definition}[Nested Sequent Calculi]\label{def:calculi} The \emph{classical calculus} $\ngrz$ consists of the rules shown in Figure~\ref{fig:calc} with $\ast = \mc$, while the \emph{intuitionistic calculus} $\nigrz$ consists of the rules shown in Figure~\ref{fig:calc} with $\ast = \mi$. We use $\nx$ with $\logic \in \set{\grz, \igrz}$ to refer to either calculus, and we let the parameter $\ast$ of Figure~\ref{fig:calc} be $\mc$ if $\logic = \grz$ and $\mi$ if $\logic = \igrz$.
\end{definition}

As usual, we refer to the formulae explicitly displayed in the conclusion of a rule as \emph{principal}, and to the formulae displayed in the premises (used to infer the principal formula) as \emph{auxiliary}. The only difference between $\ngrz$ and $\nigrz$ is the restriction imposed on the premise of $\iimpr_{\mi}$ and the strict premise of $\boxr_{\mi}$, which deletes all output formulae apart from the displayed ones. Bottom-up, these are precisely the steps that move to a new world above the current one in the intuitionistic order, where output formulae may no longer be refuted. 

By contrast, in classical models, output formulae remain refuted along $\leq$ by Lemma~\ref{lem:collapse}, as $\leq$ is symmetric, so the classical calculus need not delete them. This mirrors the approach of Das et al.~\cite{DasGieMar24}, who obtain intuitionistic G\"odel--L\"ob logic by imposing a single-succedent restriction on a labeled calculus for $\gl$. Note that the reflexive premise of $\boxr_{\mi}$ does not delete output formulae; if $A$ is refuted at the current world, no move along the intuitionistic order is required.

The following observation is immediate by inspection of the rules. It ensures that names persist upward along derivations, which is what allows us to track components across infinite branches.

\begin{lemma}[Persistence of Structure]\label{lem:persistence-structure}
Let $\nsii$ be a premise of an instance of a rule of $\nx$ with conclusion $\ns$. Then:
\begin{enumerate}

\item\label{it:ps-structure} $V_{\ns} \subseteq V_{\nsii}$ and ${\chd_{\ns}} \subseteq {\chd_{\nsii}}$;

\item\label{it:ps-input} $L_{\ns}(\namei)^{\inp} \subseteq L_{\nsii}(\namei)^{\inp}$ for each $\namei \in V_{\ns}$;

\item\label{it:ps-output} if $\nsii$ is neither the premise of $\iimpr_{\mi}$ nor the strict premise of $\boxr_{\mi}$, then $L_{\ns}(\namei)^{\outp} \subseteq L_{\nsii}(\namei)^{\outp}$ for each $\namei \in V_{\ns}$;

\item\label{it:ps-new} $V_{\nsii} \setminus V_{\ns}$ is empty unless $\nsii$ is the strict premise of $\dial$ or $\boxr_{\ast}$.\footnote{In this case $\nsii$ consists of the single name $\namei.(k+1)$, where $\namei$ names the component containing the principal formula and $k$ is the number of children of $\namei$ in $\ns$.}
\end{enumerate}
\end{lemma}

\subsection{Non-Wellfounded Proofs}\label{subsec:nwf}

A \emph{derivation} of a nested sequent $\ns$ in $\nx$ is a (potentially infinite) tree whose nodes are labeled with nested sequents such that (1)~the root is labeled with $\ns$, and (2)~every parent node is the conclusion of a rule of $\nx$ with its children the corresponding premises. A derivation is \emph{finite} if its underlying tree is finite. We define a \emph{branch} $\branch = \ns_{0}, \ns_{1}, \ldots$ to be a maximal path of nested sequents in a derivation such that $\ns_{0}$ is the conclusion of the derivation and each $\ns_{i+1}$ (if it exists) is a child of $\ns_{i}$. We refer to the nodes of a derivation and the nested sequents labeling them interchangeably. A leaf is \emph{initial} if it is an instance of $\id$ or $\botl$.

By Lemma~\ref{lem:persistence-structure}, every name occurring in a nested sequent along a branch occurs in all subsequent nested sequents of the branch, where it names the corresponding component, and the seq-trees along the branch form an increasing chain. This allows us to formulate the progress condition of non-wellfounded proofs in terms of \emph{traces}, as in~\cite{DasGieMar24}.

\begin{definition}[Trace, Progress]\label{def:trace}
Let $\branch = \ns_{0}, \ns_{1}, \ldots$ be an infinite branch of a derivation. A \emph{trace} along $\branch$ is a sequence $(\namei_{i})_{i \in \mathbb{N}}$ of names such that $\namei_{i} \in V_{\ns_{i}}$ for each $i \in \mathbb{N}$, and either $\namei_{i+1} = \namei_{i}$, or $\namei_{i} \chd_{\ns_{i+1}} \namei_{i+1}$, in which case we call $i$ a \emph{progress point} of the trace. A trace is \emph{progressing} \iffi it has infinitely many progress points, and $\branch$ is \emph{progressing} \iffi there exists a progressing trace along $\branch$.
\end{definition}

The \emph{limit seq-tree} of an infinite branch $\branch = \ns_{0}, \ns_{1}, \ldots$ is the tree
$$
\tr{\branch} := (\bigcup_{i} V_{\ns_{i}}, \bigcup_{i} \chd_{\ns_{i}}),$$
which is well defined by Lemma~\ref{lem:persistence-structure}. Progress has the following graph-theoretic characterization, which we will use freely.

\begin{lemma}\label{lem:progress-path}
An infinite branch $\branch$ is progressing \iffi its limit seq-tree $\tr{\branch}$ contains an infinite path $\namei_{0} \chd \namei_{1} \chd \namei_{2} \chd \cdots$.
\end{lemma}

\begin{proof} For the forward direction, observe that the names $\namei_{i}$ of a progressing trace at which the trace moves form an infinite path in $\tr{\branch}$. For the backward direction, let $\namei_{0} \chd \namei_{1} \chd \cdots$ be an infinite path in $\tr{\branch}$. As every name of $\tr{\branch}$ is reachable from the root $\rt$, we may assume that $\namei_{0} = \rt$. Since $V_{\ns_{i}}$ is finite and closed under prefixes, there is a largest $k(i)$ such that $\namei_{k(i)} \in V_{\ns_{i}}$, and then $\namei_{0}, \ldots, \namei_{k(i)} \in V_{\ns_{i}}$. By Lemma~\ref{lem:persistence-structure}, names persist and each rule introduces at most one name, so $k(i) \leq k(i+1) \leq k(i)+1$. Moreover, $k(i)$ is unbounded, as every $\namei_{k}$ eventually occurs. Hence, $(\namei_{k(i)})_{i \in \mathbb{N}}$ is a trace along $\branch$, that is, if $k(i+1) = k(i)$, the trace stays put; otherwise $k(i+1) = k(i)+1$ and $\namei_{k(i)} \chd_{\ns_{i+1}} \namei_{k(i+1)}$, so $i$ is a progress point. As $k(i)$ increases infinitely often, the trace is progressing.
\end{proof}

\begin{definition}[Non-wellfounded Proof]\label{def:nwf-proof} A \emph{non-wellfounded proof} of a nested sequent $\ns$ in $\nx$ is a derivation of $\ns$ in $\nx$ such that every leaf is initial and every infinite branch is progressing. We let $\nwf{\ngrz}$ and $\nwf{\nigrz}$ denote the non-wellfounded calculi obtained by letting the set of provable sequents
be determined by non-wellfounded proofs. We write $\nwf{\nx} \provesnwf \ns$ \iffi a non-wellfounded proof of $\ns$ exists in $\nx$. A formula $A$ is \emph{provable} in $\nwf{\nx}$ \iffi $\nwf{\nx} \provesnwf A^{\outp}$.
\end{definition}


\subsection{Cyclic Proofs}\label{subsec:cyclic}

Cyclic proofs are finite derivations in which every non-initial leaf, called a \emph{bud}, is linked to an earlier nested sequent on its branch, called its \emph{companion}, by a \emph{loop}. As in~\cite{AguPac25,LyoZen26}, buds and companions need not be identical; instead, the loop maps the components of the companion to those of the bud, and it must make progress along the nestings. The condition that progress may not be undone is formulated relative to the order in which names are created along the branch.

\begin{definition}[Creation Order]\label{def:creation-order}
Let $\ns$ be a node in a derivation and let $\ns_{0}, \ldots, \ns_{n} = \ns$ be the path from the root of the derivation to $\ns$. For $\namei \in V_{\ns}$, let $\iota(\namei) := \min\set{i \leq n \mid \namei \in V_{\ns_{i}}}$ be the \emph{creation index} of $\namei$. We define the \emph{creation order} $\cre{\ns}$ on $V_{\ns}$ by setting $\namei \cre{\ns} \nameii$ \iffi either $\iota(\namei) < \iota(\nameii)$, or $\iota(\namei) = \iota(\nameii) = 0$ and $\namei$ precedes $\nameii$ in the shortlex order on $\names$, which compares names first by length and then lexicographically.
\end{definition}

By Lemma~\ref{lem:persistence-structure}, each rule introduces at most one name, so $\cre{\ns}$ is a strict linear order on $V_{\ns}$. Moreover, if $\nsii$ lies on the path from the root to $\ns$, then $V_{\nsii} \subseteq V_{\ns}$ and $\cre{\nsii}$ is the restriction of $\cre{\ns}$ to $V_{\nsii}$.

\begin{definition}[Loop]\label{def:loop}
Let $\nsii$ and $\ns$ be nodes in a derivation such that $\nsii$ lies strictly below $\ns$ on the path from the root to $\ns$. A \emph{loop} from $\nsii$ to $\ns$ is a pair $(v, \nameiii)$ consisting of a function $v : V_{\nsii} \to V_{\ns}$ and a name $\nameiii \in V_{\nsii}$, called the \emph{progress name}, such that the following hold for all $\namei, \nameii \in V_{\nsii}$:
\begin{enumerate}[label=\textup{(L\arabic*)}, ref=\textup{(L\arabic*)}, leftmargin=3.2em, labelwidth=2.6em, labelsep=0.6em, align=left]
\item\label{it:L1} $L_{\nsii}(\namei) \subseteq L_{\ns}(v(\namei))$;
\item\label{it:L2} if $\namei \chd_{\nsii} \nameii$, then $v(\namei) \rchs_{\ns} v(\nameii)$;
\item\label{it:L3} $\nameiii \rchs_{\ns} v(\nameiii)$;
\item\label{it:L4} if $\namei \cre{\nsii} \nameiii$, then $v(\namei) = \namei$ or $\namei \rchs_{\ns} v(\namei)$.
\end{enumerate}
\end{definition}

\begin{figure}[t]
\small
\newcommand{\cpnode}[2]{\tikz[remember picture, baseline=(#1.base)]{\node[inner sep=0pt, outer sep=2pt] (#1) {#2};}}
\begin{prooftree}
\AxiomC{$\prf_{1}$}
\noLine
\UnaryInfC{$\Gamma, p^{\inp}$}
  \AxiomC{$\prf_{2}$}
  \noLine
  \UnaryInfC{$\Gamma, [p^{\inp}, \Delta, \inot p^{\inp}]$}
    \AxiomC{$\prf_{3}$}
    \noLine
    \UnaryInfC{$\Gamma, [p^{\inp}, \Delta, [\inot p^{\inp}, \Delta, p^{\inp}]]$}
    \AxiomC{\cpnode{bud}{$\Gamma, [p^{\inp}, \Delta, [\inot p^{\inp}, \Delta, [p^{\inp}]]]$}}
    \RightLabel{$\dial$}
    \BinaryInfC{$\Gamma, [p^{\inp}, \Delta, [\inot p^{\inp}, \Delta]]$}
    \RightLabel{$\boxl, \conl$}
    \UnaryInfC{$\Gamma, [p^{\inp}, \Delta, [\inot p^{\inp}]]$}
  \RightLabel{$\dial$}
  \BinaryInfC{$\Gamma, [p^{\inp}, \Delta]$}
  \RightLabel{$\boxl, \conl$}
  \UnaryInfC{\cpnode{comp}{$\Gamma, [p^{\inp}]$}}
\RightLabel{$\dial$}
\BinaryInfC{$\Gamma$}
\RightLabel{$\boxl, \conl$}
\UnaryInfC{$(\Box E \iimp \bot)^{\outp}, \Box E^{\inp}, \bot^{\outp}$}
\RightLabel{$\iimpr_{\ast}$}
\UnaryInfC{$(\Box E \iimp \bot)^{\outp}$}
\end{prooftree}
\noindent\begin{tikzpicture}[remember picture, overlay]
\draw[->, >=stealth, densely dashed, rounded corners=3pt]
  ([yshift=1.5pt]bud.east) -- ++(7mm,0) |- node[pos=0.25, left, font=\footnotesize] {$(v,1)$} (comp.east);
\end{tikzpicture}

\medskip
\begin{center}
\begin{tikzpicture}[
    comp/.style={inner sep=1.5pt, outer sep=1pt},
    nm/.style={font=\scriptsize, inner sep=1pt},
    vmap/.style={->, >=stealth, densely dashed, shorten >=1pt, shorten <=1pt},
  ]
  \node[comp] (g0) at (0,1.3) {$\Gamma$};
  \node[comp] (g1) at (1.9,1.3) {$p^{\inp}, \Delta$};
  \node[comp] (g2) at (4.0,1.3) {$\inot p^{\inp}, \Delta$};
  \node[comp] (g3) at (5.9,1.3) {$p^{\inp}$};
  \draw (g0) -- (g1) -- (g2) -- (g3);
  \node[nm, above=0pt of g0] {$\rt$};
  \node[nm, above=0pt of g1] {$1$};
  \node[nm, above=0pt of g2] {$1.1$};
  \node[nm, above=0pt of g3] {$1.1.1$};
  \node[comp] (h0) at (0,0) {$\Gamma$};
  \node[comp] (h1) at (1.9,0) {$p^{\inp}$};
  \draw (h0) -- (h1);
  \node[nm, below=0pt of h0] {$\rt$};
  \node[nm, below=0pt of h1] {$1$};
  \draw[vmap] (h0) -- node[left, font=\footnotesize] {$v$} (g0);
  \draw[vmap] (h1) to[bend right=10] node[below right, font=\footnotesize] {$v$} (g3);
  \node[anchor=east] at (-0.7,1.3) {bud $\ns$:};
  \node[anchor=east] at (-0.7,0) {companion $\nsii$:};
\end{tikzpicture}
\end{center}
\caption{A cyclic proof of $(\Box E \iimp \bot)^{\outp}$ is shown at the top, with $\Gamma$, $\Delta$, $\prf_{1}$, $\prf_{2}$, and $\prf_{3}$ as in Example~\ref{ex:cyclic-proof}; the dashed arrow leads from the bud $\ns$ to its companion $\nsii$. The loop $(v, 1)$ is shown below as a map from the seq-tree of $\nsii$ to that of $\ns$.
\label{fig:example}}
\end{figure}

Condition~(L1) states that the bud contains the image of the companion, and (L2) states that $v$ maps the tree structure of the companion into that of the bud. Condition~(L3) demands that the progress name moves strictly forward along the nestings, and (L4) demands that no name created before the progress name moves upwards or sideways. Names created after the progress name are unconstrained by (L4) and may be mapped to arbitrary components consistent with (L1) and (L2).

\begin{definition}[Cyclic Proof]\label{def:cyclic-proof}
A \emph{cyclic proof} of a nested sequent $\ns$ in $\nx$ is a tuple $\prf = (\der, \budset, c, \set{(v_{\nsii}, \nameiii_{\nsii})}_{\nsii \in \budset})$ such that:
\begin{enumerate}
\item $\der$ is a finite derivation of $\ns$ in $\nx$;
\item $\budset$ is a set of leaves of $\der$, called \emph{buds}, and every leaf of $\der$ not in $\budset$ is initial;
\item $c$ maps each bud $\nsii$ to a node $c(\nsii)$ strictly below $\nsii$ on the path from the root of $\der$ to $\nsii$, called the \emph{companion} of $\nsii$;
\item for each bud $\nsii$, $(v_{\nsii}, \nameiii_{\nsii})$ is a loop from $c(\nsii)$ to $\nsii$.
\end{enumerate}
We let $\cyc{\ngrz}$ and $\cyc{\nigrz}$ denote the calculi determined by cyclic proofs, and we write $\cyc{\nx} \provesnwf \ns$ \iffi a cyclic proof of $\ns$ exists in $\nx$. A formula $A$ is \emph{provable} in $\cyc{\nx}$ \iffi $\cyc{\nx} \provesnwf A^{\outp}$.
\end{definition}

Our loops are more liberal than those of Aguilera and Pacheco~\cite{AguPac25} in the labeled sequent setting, which are injective, map relational atoms to relational atoms, and satisfy the analogue of (L4) for \emph{all} labels. We weaken (L4) because the infinite path lemma (Section~\ref{sec:completeness}) requires it, yet the remaining condition still suffices for unraveling (Section~\ref{sec:soundness}), where it prevents one cycle from undoing the progress of another when several buds are interleaved.

\begin{example}\label{ex:cyclic-proof}
Let $E := \dia p \land \dia \inot p$. Observe that the formula $\Box E \iimp \bot$ is valid: by Lemma~\ref{lem:basic-facts}\ref{it:unfold-dia}, any world satisfying $\Box E$ would start an infinite path $u_{0} \R u_{1} \R u_{2} \R \cdots$ of worlds satisfying $\Box E$, contradicting~(T).

Figure~\ref{fig:example} gives a cyclic proof of $(\Box E \iimp \bot)^{\outp}$, which is the same in $\ngrz$ and $\nigrz$ since $\iimpr_{\ast}$ is applied in an empty context. We use the abbreviations
\[
\Delta := E^{\inp}, \dia p^{\inp}, \dia \inot p^{\inp}
\quad\text{and}\quad
\Gamma := (\Box E \iimp \bot)^{\outp}, \Box E^{\inp}, \bot^{\outp}, \Delta.
\]
For readability, we omit the (cyclic) subproofs $\prf_{1}$, $\prf_{2}$, and $\prf_{3}$, which are straightforward to construct. Above the companion $\nsii$, the main branch runs through strict premises of $\dial$, which create components containing $p^{\inp}$, $\inot p^{\inp}$, and again $p^{\inp}$. The resulting bud $\ns$ loops back to $\nsii$ via $(v, 1)$, where $v(\rt) := \rt$ and $v(1) := 1.1.1$. As the bottom of Figure~\ref{fig:example} shows, $v$ maps each component of $\nsii$ to one containing its formulae (L1) and the edge $\rt \chd 1$ to a path (L2), moves the progress name $1$ strictly forward (L3), and fixes $\rt$, the only name created before $1$ (L4).
\end{example}

\section{Soundness}\label{sec:soundness}

We first establish the soundness of non-wellfounded proofs by an infinite descent argument. Afterward, we show every cyclic proof can be \emph{unraveled} into a non-wellfounded proof (Section~\ref{subsec:unraveling}), from which the soundness of cyclic proofs follows. Unlike for Gentzen sequents, this step is non-trivial: a bud need not be identical to its companion, so the derivation above the companion cannot simply be copied onto the bud. For linear nested sequents, this was addressed by shifting rule applications forward along the sequent~\cite{LyoZen26}, whereas we lift derivations along loops via homomorphisms. 

The crux is to show that every infinite branch of the unraveling is progressing, even when it passes through several buds in turn; condition (L4) is key here, as it prevents one cycle from undoing the progress made by another. In contrast to Aguilera and Pacheco~\cite[Thm.~5]{AguPac25}, who claim progress from that of the individual cycles via K\H{o}nig's lemma, we track the images of names under the loops composed along a branch and use the creation order to show that one of them moves strictly forward infinitely often. 
Throughout this section, models are classical whenever $\logic = \grz$.


The output rules of $\nigrz$ that delete output formulae move, bottom-up, from the world assigned to a component to a world above it in the intuitionistic order, as is usual in multisequent systems for intuitionistic modal logics~\cite{Lyo25,Lyo26,Sim94}. The following lemma shows that the worlds assigned to the remaining components can be adjusted accordingly.

\begin{lemma}\label{lem:int-lift}
Let $\ns$ be a nested sequent with $\namei \in V_{\ns}$, let $\M = (\W, \leq, \R, \V)$ be a model, and let $\mint{\cdot}$ be an $\M$-interpretation such that $\mint{\nameii} \R \mint{\nameii'}$ whenever $\nameii \chd_{\ns} \nameii'$. For every $w' \in \W$ with $\mint{\namei} \leq w'$, there exists an $\M$-interpretation $\mint{\cdot}'$ such that $\mint{\namei}' = w'$, $\mint{\nameii} \leq \mint{\nameii}'$ for all $\nameii \in V_{\ns}$, and $\mint{\nameii}' \R \mint{\nameii'}'$ whenever $\nameii \chd_{\ns} \nameii'$.
\end{lemma}

Each rule application, read bottom-up, either keeps the world assigned to every component or, for in the case of the rule $\iimpr_{\mi}$ and $\boxr_{\mi}$, moves some worlds up along $\leq$. The following lemma states this precisely and is the semantic counterpart of Lemma~\ref{lem:persistence-structure}. As the proof is standard, we defer it to Appendix~\ref{app}.

\begin{lemma}[Local Soundness]\label{lem:local-soundness}
Let $\mint{\cdot}$ refute the conclusion $\ns$ of an instance of a rule of $\nx$ on a model $\M$. Then, the instance is not initial, and some premise $\nsii$ is refuted on $\M$ by an $\M$-interpretation $\mint{\cdot}'$ with $\mint{\nameii} \leq \mint{\nameii}'$ for all $\nameii \in V_{\ns}$.
\end{lemma}

\begin{theorem}[Soundness of Non-Wellfounded Proofs]\label{thm:nwf-soundness}
If $\nwf{\nx} \provesnwf \ns$, then $\ns$ is valid if $\logic = \igrz$, and classically valid if $\logic = \grz$.
\end{theorem}

\begin{proof}
Let $\prf$ be a non-wellfounded proof of $\ns$, and suppose, towards a contradiction, that $\mint{\cdot}_{0}$ refutes $\ns$ on a model $\M = (\W, \leq, \R, \V)$. By repeatedly applying Lemma~\ref{lem:local-soundness}, we obtain a branch $\ns = \ns_{0}, \ns_{1}, \ldots$ of $\prf$ together with $\M$-interpretations $\mint{\cdot}_{i}$ refuting $\ns_{i}$ such that $\mint{\nameii}_{i} \leq \mint{\nameii}_{i+1}$ for all $\nameii \in V_{\ns_{i}}$. This branch cannot end, since every leaf of $\prf$ is initial and initial sequents are not refutable; hence, it is infinite and therefore progressing. By Lemma~\ref{lem:progress-path}, its limit seq-tree contains an infinite path $\namei_{0} \chd \namei_{1} \chd \cdots$. For each $k$, let $n_{k}$ be the creation index of $\namei_{k+1}$ along the branch, so that $\namei_{k} \chd \namei_{k+1}$ in $\ns_{n_{k}}$ and $n_{0} < n_{1} < \cdots$, and set $w_{k} := \mint{\namei_{k}}_{n_{k}}$. Then:
\[
w_{k} = \mint{\namei_{k}}_{n_{k}} \mathrel{\R} \mint{\namei_{k+1}}_{n_{k}} \leq \mint{\namei_{k+1}}_{n_{k+1}} = w_{k+1},
\]
where the inequality holds since images only move upwards along $\leq$. By (F2), there is a $u_{k}$ with $w_{k} \leq u_{k} \R w_{k+1}$, for each $k \in \mathbb{N}$. The resulting infinite path $w_{0} \leq u_{0} \R w_{1} \leq u_{1} \R \cdots$ contradicts condition (T).
\end{proof}

\section{Unraveling Cyclic Proofs}\label{subsec:unraveling}


We now show that every cyclic proof can be unraveled into a non-wellfounded proof. The key observation is that loops are homomorphisms of nested sequents, and that derivations can be lifted along homomorphisms rule by rule. 

While this unraveling procedure is similar in spirit to the one used for $\mathsf{LTL}$ in the context of linear nested sequents (i.e., finite sequences of Gentzen sequents)~\cite{LyoZen26}, the two differ in how the derivation above a companion is carried over to its buds. For $\mathsf{LTL}$, rules only relate adjacent components as the next-time relation is not transitive, so this is done by shifting all rule applications forward by a fixed number of components, which relies on companions and buds being saturated and sharing their last component. 

In our setting, the transitivity of $\Rr$ is built into the propagation rules $\boxl$ and $\diar$, which act along reachability rather than the child relation, so rule instances can be replayed along homomorphisms that stretch edges into paths; e.g., in Example~\ref{ex:cyclic-proof}, the propagation of $E^{\inp}$ from $\rt$ to $1$ above the companion becomes a propagation from $\rt$ to $1.1.1$ above the bud. As a result, no saturation conditions or shifting are required; since components carry names and loops map names to names, the derivation above a companion can be transported directly onto each of its buds.

\begin{definition}[Homomorphism]\label{def:homomorphism}
Let $\nsii$ and $\ns$ be nested sequents. A function $h : V_{\nsii} \to V_{\ns}$ is a \emph{homomorphism} from $\nsii$ to $\ns$ \iffi for all $\namei, \nameii \in V_{\nsii}$:
\begin{enumerate}[label=\textup{(H\arabic*)}, ref=\textup{(H\arabic*)}, leftmargin=3.2em, labelwidth=2.6em, labelsep=0.6em, align=left]
\item\label{it:H1} $L_{\nsii}(\namei) \subseteq L_{\ns}(h(\namei))$;
\item\label{it:H2} if $\namei \chd_{\nsii} \nameii$, then $h(\namei) \rchs_{\ns} h(\nameii)$.
\end{enumerate}
\end{definition}

Every loop $(v, \nameiii)$ yields a homomorphism $v$, since (H1) and (H2) coincide with (L1) and (L2). Homomorphisms are closed under composition, and they preserve reachability, i.e., if $\namei \rch_{\nsii} \nameii$, then $h(\namei) \rch_{\ns} h(\nameii)$, and if $\namei \rchs_{\nsii} \nameii$, then $h(\namei) \rchs_{\ns} h(\nameii)$.

\begin{lemma}[Lifting]\label{lem:lifting}
Let $\ru$ be an instance of a rule of $\nx$ with conclusion $\nsii$ and premises $\nsii_{1}, \ldots, \nsii_{n}$, and let $h$ be a homomorphism from $\nsii$ to a nested sequent $\ns$. Then, there is an instance $\ru^{h}$ of the same rule with conclusion $\ns$ and premises $\ns_{1}, \ldots, \ns_{n}$, together with homomorphisms $h_{i}$ from $\nsii_{i}$ to $\ns_{i}$ for $i \in [n]$, such that:
\begin{enumerate}
\item if $\nsii_{i}$ contains a new name $\namei.j$ introduced by $\ru$ as a child of $\namei$, then $\ns_{i}$ contains a new name $h(\namei).j'$ introduced by $\ru^{h}$ as a child of $h(\namei)$, and $h_{i} = h \cup \set{(\namei.j, h(\namei).j')}$; otherwise $h_{i} = h$;
\item if $\ru$ is an instance of $\id$ or $\botl$, then so is $\ru^{h}$ (i.e., $n = 0$ and $\ns$ is initial).
\end{enumerate}
\end{lemma}

\begin{proof} Let $\namei$ be the name of the component of $\nsii$ containing the principal formula of $\ru$. By (H1), $\ns$ contains the principal formula in $h(\namei)$, and $\ru^{h}$ is the instance of the same rule with the same principal formula in $h(\namei)$. For initial rules, (H1) ensures that $p^{\inp}, p^{\outp} \in L_{\ns}(h(\namei))$, respectively $\bot^{\inp} \in L_{\ns}(h(\namei))$. 

For the propagation rules $\boxl$ and $\diar$ applied from $\namei$ to $\nameii$, the side condition $h(\namei) \rch h(\nameii)$ holds by (H2), and we propagate to $h(\nameii)$. For the strict premises of $\dial$ and $\boxr_{\ast}$, $\ru^{h}$ appends a new nesting to $h(\namei)$, named $h(\namei).j'$ where $j'-1$ is the number of children of $h(\namei)$ in $\ns$, containing the same auxiliary formula as the new component $\namei.j$ of $\nsii_{i}$.

It remains to verify (H1) and (H2) for each $h_{i}$. Condition (H2) is preserved because the edges of $\nsii_{i}$ are those of $\nsii$, together with $\namei \chd \namei.j$ for strict premises, which is mapped to $h(\namei) \chd h(\namei).j'$. For (H1), the premise $\nsii_{i}$ arises from $\nsii$ by adding auxiliary formulae to $\namei$ (or to the component $\nameii$ reached by propagation, or to the new component), and $\ns_{i}$ arises from $\ns$ by adding the same formulae to $h(\namei)$ (respectively $h(\nameii)$, or the new component $h(\namei).j'$). If the rule deletes output formulae, i.e., for the premise of $\iimpr_{\mi}$ and the strict premise of $\boxr_{\mi}$, then the only output formulae of $\nsii_{i}$ are the displayed ones in $\namei$ (and $\namei.j$), which also occur in $h(\namei)$ (and $h(\namei).j'$) in $\ns_{i}$, while input formulae are untouched in both. Because the rules are cumulative, no formula is removed from any component apart from these deletions, so (H1) holds.
\end{proof}

We remark that cumulativity is essential in the proof above: if principal formulae were consumed, then for a non-injective $h$ the consumption of a formula in $h(\namei)$ could invalidate (H1) for another name $\nameii$ with $h(\nameii) = h(\namei)$.

Let $\prf = (\der, \budset, c, \set{(v_{\nsbud}, \nameiii_{\nsbud})}_{\nsbud \in \budset})$ be a cyclic proof of $\ns$ in $\nx$. Companions are inner nodes of $\der$, since they lie strictly below a leaf, and so they are not buds. A \emph{configuration} is a pair $(\nscon, h)$ such that $\nscon$ is a node of $\der$ that is not a bud and $h$ is a homomorphism from  $\nscon$ to some nested sequent. The unraveling of $\prf$ is built by lifting the rule instances of $\der$ along homomorphisms; whenever a bud is reached, we continue from its companion, composing the current homomorphism with the loop.

\begin{definition}[Unraveling]\label{def:unraveling}
The \emph{unraveling} $\unr{\prf}$ of $\prf$ is the (potentially infinite) labeled tree defined corecursively as follows. Each node of $\unr{\prf}$ is labeled with a nested sequent $\nsiii$ and a configuration $(\nscon, h)$ with $h$ a homomorphism from $\nscon$ to $\nsiii$; the root is labeled with $\ns$ and $(\nscon_{0}, \mathrm{id})$, where $\nscon_{0}$ is the root of $\der$. Consider a node labeled with $\nsiii$ and $(\nscon, h)$.
\begin{itemize}
\item If $\nscon$ is a leaf of $\der$, then $\nscon$ is initial, and the node is a leaf of $\unr{\prf}$.
\item Otherwise, $\nscon$ is the conclusion of an instance $\ru$ in $\der$ with premises $\nscon_{1}, \ldots, \nscon_{n}$. Let $\ru^{h}$, with premises $\nsiii_{1}, \ldots, \nsiii_{n}$ and homomorphisms $h_{1}, \ldots, h_{n}$, be given by Lemma~\ref{lem:lifting}. The node has $n$ children, where the $i$th child is labeled with $\nsiii_{i}$ and the configuration $(\nscon_{i}, h_{i})$ if $\nscon_{i}$ is not a bud, and $(c(\nscon_{i}), h_{i} \circ v_{\nscon_{i}})$ if $\nscon_{i}$ is a bud.
\end{itemize}
\end{definition}

In the second case, $h_{i} \circ v_{\nscon_{i}}$ is a homomorphism from $c(\nscon_{i})$ to $\nsiii_{i}$, as a composition of homomorphisms. We call a transition from a node to a child of the second kind a \emph{jump} through the bud $\nscon_{i}$.

\begin{lemma}\label{lem:unraveling-derivation}
$\unr{\prf}$ is a derivation of $\ns$ in $\nx$, all of whose leaves are initial.
\end{lemma}

\begin{proof}
By construction, each inner node of $\unr{\prf}$ is the conclusion of the rule instance $\ru^{h}$ with its children as premises. A leaf of $\unr{\prf}$ has a configuration $(\nscon, h)$ in which $\nscon$ is a leaf of $\der$ that is not a bud, i.e., an initial leaf; therefore, the node is initial by Lemma~\ref{lem:lifting}.
\end{proof}

It remains to show that every infinite branch of $\unr{\prf}$ is progressing. This is where condition (L4) on loops is used.

\begin{lemma}[Progress]\label{lem:unraveling-progress}
Every infinite branch of $\unr{\prf}$ is progressing.
\end{lemma}

\begin{proof} Let $\nsiii_{0}, \nsiii_{1}, \ldots$ be an infinite branch of $\unr{\prf}$ with configurations $(\nscon_{i}, h_{i})$. Each transition from $i$ to $i+1$ is either \emph{ordinary}, in which case $\nscon_{i+1}$ is a premise of $\nscon_{i}$ in $\der$ and $h_{i+1}$ extends $h_{i}$, or a jump through a bud $\nsbud$, in which case $\nscon_{i+1} = c(\nsbud)$ and $h_{i+1} = h' \circ v_{\nsbud}$ for a homomorphism $h'$ from $\nsbud$ to $\nsiii_{i+1}$ extending $h_{i}$. Since $\der$ is finite, infinitely many transitions are jumps.

Among the companions that are the target of infinitely many jumps, let $\nsii^{\ast}$ be one of minimal depth in $\der$. Only finitely many jumps target companions of smaller depth. Consider any jump after the last of these, through a bud $\nsbud$ reached from a visit to $\nsii^{\ast}$ by ordinary transitions. Then, $\nsbud$ lies in the subtree of $\der$ rooted at $\nsii^{\ast}$, and $c(\nsbud)$ lies on the path from the root of $\der$ to $\nsbud$ and has depth at least that of $\nsii^{\ast}$; hence, it lies in this subtree as well. 

By induction, there is an index $i_{0}$ such that $\nscon_{i}$ lies in the subtree of $\der$ rooted at $\nsii^{\ast}$ for all $i \geq i_{0}$. By Lemma~\ref{lem:persistence-structure}, $V_{\nsii^{\ast}} \subseteq V_{\nscon_{i}}$ for all $i \geq i_{0}$, and all creation orders $\cre{\nscon_{i}}$ restrict to $\cre{\nsii^{\ast}}$ on $V_{\nsii^{\ast}}$. For $\namei \in V_{\nsii^{\ast}}$ and $i \geq i_{0}$, we call $h_{i}(\namei)$ the \emph{current image} of $\namei$. We make the following observations, for $i \geq i_{0}$ and $\namei \in V_{\nsii^{\ast}}$:
\begin{enumerate}
\item\label{it:ordinary} If the transition from $i$ to $i+1$ is ordinary, then $h_{i+1}(\namei) = h_{i}(\namei)$.
\item\label{it:jump} If it is a jump through $\nsbud$ with progress name $\nameiii_{\nsbud}$, then: if $\namei = \nameiii_{\nsbud}$, then $h_{i}(\namei) \rchs h_{i+1}(\namei)$ by (L3); if $\namei \cre{c(\nsbud)} \nameiii_{\nsbud}$, then $h_{i+1}(\namei) = h_{i}(\namei)$ or $h_{i}(\namei) \rchs h_{i+1}(\namei)$ by (L4). Both claims use that $h'$ extends $h_{i}$ and preserves $\rchs$.
\end{enumerate}
For a jump through $\nsbud$ targeting $\nsii^{\ast}$, we have $\nameiii_{\nsbud} \in V_{\nsii^{\ast}}$. As infinitely many jumps target $\nsii^{\ast}$ and $V_{\nsii^{\ast}}$ is finite, there is a $\cre{\nsii^{\ast}}$-least name $\nameiii^{\ast} \in V_{\nsii^{\ast}}$ such that $\nameiii_{\nsbud} = \nameiii^{\ast}$ for infinitely many of the jumps along the branch. Each of the finitely many names $\namei \cre{\nsii^{\ast}} \nameiii^{\ast}$ occurs as the progress name of only finitely many jumps. Hence, there is an index $i_{1} \geq i_{0}$ such that, for every jump after $i_{1}$ through a bud $\nsbud$, either $\nameiii_{\nsbud} = \nameiii^{\ast}$, or $\nameiii^{\ast} \cre{c(\nsbud)} \nameiii_{\nsbud}$. The latter holds in particular if $\nameiii_{\nsbud} \notin V_{\nsii^{\ast}}$, since then $\nameiii_{\nsbud}$ was created after all names of $\nsii^{\ast}$. By the observations above, the current images $h_{i}(\nameiii^{\ast})$ for $i \geq i_{1}$ form a sequence in which each element is equal to or strictly reachable from its predecessor, and infinitely many steps are strict. By Lemma~\ref{lem:persistence-structure}, these strict reachabilities persist along the branch, so the limit seq-tree of the branch contains an infinite path. The branch is progressing by Lemma~\ref{lem:progress-path}.
\end{proof}

\begin{theorem}[Unraveling]\label{thm:unraveling}
Every cyclic proof of a nested sequent $\ns$ in $\nx$ can be transformed into a non-wellfounded proof of $\ns$ in $\nx$, namely its unraveling. In particular, if $\cyc{\nx} \provesnwf \ns$, then $\nwf{\nx} \provesnwf \ns$.
\end{theorem}

\begin{proof}
By Lemmas~\ref{lem:unraveling-derivation} and~\ref{lem:unraveling-progress}.
\end{proof}

\begin{corollary}[Soundness of Cyclic Proofs]\label{cor:cyc-soundness} If $\cyc{\nx} \provesnwf \ns$, then $\ns$ is valid if $\logic = \igrz$, and classically valid if $\logic = \grz$.
\end{corollary}

\begin{proof}
By Theorems~\ref{thm:unraveling} and~\ref{thm:nwf-soundness}.
\end{proof}

Let us end this section by discussing three features of the unraveling procedure. First, the procedure is uniform. Since loops are homomorphisms, the subtree of a companion is mapped into each of its buds, rather than by shifting individual rule applications as in~\cite{LyoZen26}. Second, the procedure relies on two design choices of our calculi, namely cumulativity, which makes lifting along non-injective homomorphisms possible, and condition (L4), which lets the progress argument of Lemma~\ref{lem:unraveling-progress} go through. Third, the argument makes no assumptions on the branching of the trees involved; in particular, the limit seq-trees of branches of $\unr{\prf}$ may be infinitely branching.

\section{Completeness}\label{sec:completeness}

In this section, we prove that our cyclic calculi are complete. Following Aguilera and Pacheco~\cite{AguPac25}, we think of proof-search as a game between two players, \prover \ and \refuter, where \prover \ wins if an initial sequent is reached or a loop occurs. Since the winning condition is open, the game is determined by the Gale--Stewart theorem~\cite{GalSte53}. A winning strategy for \prover \ yields a cyclic proof, whereas a winning strategy for \refuter \ yields a counter-model. The key technical tool for the latter is the \emph{infinite path lemma} (Theorem~\ref{thm:infinite-path}), which guarantees that loops arise along non-terminating proof-search, provided that nestings form an infinite path in the limit. This lemma also underlies our cycle recognition result (Theorem~\ref{thm:cycle-recognition}).

\subsection{The Proof-Search Game}\label{subsec:game}

We first identify when no further (bottom-up) rule applications are needed in a nested sequent.

\begin{definition}[Saturation]\label{def:saturation}
A nested sequent $\ns$ is \emph{saturated} (relative to $\nx$) \iffi for all $\namei, \nameii \in V_{\ns}$ with $\Gamma := L(\namei)$ and $\namei \rch \nameii$, the following hold:
\begin{enumerate}[label=\textup{(S\arabic*)}, ref=\textup{(S\arabic*)}, leftmargin=3.2em, labelwidth=2.6em, labelsep=0.6em, align=left]

\item\label{it:S1} if $A \land B^{\inp} \in \Gamma$, then $A^{\inp}, B^{\inp} \in \Gamma$; and if $A \lor B^{\outp} \in \Gamma$, then $A^{\outp}, B^{\outp} \in \Gamma$;

\item\label{it:S2} if $A \lor B^{\inp} \in \Gamma$, then $A^{\inp} \in \Gamma$ or $B^{\inp} \in \Gamma$; and if $A \land B^{\outp} \in \Gamma$, then $A^{\outp} \in \Gamma$ or $B^{\outp} \in \Gamma$;

\item\label{it:S3} if $A \iimp B^{\inp} \in \Gamma$, then $A^{\outp} \in \Gamma$ or $B^{\inp} \in \Gamma$;

\item\label{it:S4} if $\Box A^{\inp} \in \Gamma$, then $A^{\inp} \in L(\nameii)$; and if $\dia A^{\outp} \in \Gamma$, then $A^{\outp} \in L(\nameii)$;

\item\label{it:S5} if $\dia A^{\inp} \in \Gamma$, then either $A^{\inp} \in \Gamma$ or $A^{\inp} \in L(\namei.j)$ for some child $\namei.j$ of $\namei$.
\end{enumerate}
Moreover, if $\logic = \grz$, the following is also imposed:
\begin{enumerate}[label=\textup{(S\arabic*)}, ref=\textup{(S\arabic*)}, leftmargin=3.2em, labelwidth=2.6em, labelsep=0.6em, align=left, start=6]
\item\label{it:S6} if $A \iimp B^{\outp} \in \Gamma$, then $A^{\inp}, B^{\outp} \in \Gamma$; and if $\Box A^{\outp} \in \Gamma$, then either $A^{\outp} \in \Gamma$ or $A^{\outp} \in L(\namei.j)$ for some child $\namei.j$ of $\namei$.
\end{enumerate}
\end{definition}

We call $\conl$, $\disr$, $\disl$, $\conr$, $\iimpl$, $\boxl$, $\diar$, and $\dial$ the \emph{saturation rules} of $\nx$, which also include $\iimpr_{\mc}$ and $\boxr_{\mc}$ if $\logic = \grz$. The remaining non-initial rules of $\nigrz$, namely $\iimpr_{\mi}$ and $\boxr_{\mi}$, are called \emph{jump rules}. An instance of a saturation rule is \emph{productive} if its principal formula, together with the components involved, witnesses a violation of the corresponding saturation condition. Consequently, each premise of a productive instance properly extends its conclusion. 

Every unsaturated nested sequent is the conclusion of a productive instance of a saturation rule. We therefore fix a \emph{selection function} $\mathsf{sel}$ that assigns such an instance $\mathsf{sel}(\ns)$ to every unsaturated $\ns$. For example, $\mathsf{sel}(\ns)$ may be the productive instance whose principal component comes first in the shortlex order on $\names$ and whose principal formula comes first in a fixed enumeration of $\lang$. Only productivity of $\mathsf{sel}(\ns)$ is used below, so any such choice works. We call the application of $\iimpr_{\mi}$, or the strict premise of $\boxr_{\mi}$, a \emph{deleting step} since these are the only steps that remove formulae.

\begin{definition}[Proof-Search Game]\label{def:game}
Let $\ns$ be a nested sequent. The \emph{proof-search game} $\gm(\ns)$ for $\nx$ is played by \prover\ and \refuter, who build a sequence of nested sequents $\ns = \ns_{0}, \ns_{1}, \ldots$, called a \emph{play}, as follows. Suppose that $\ns_{0}, \ldots, \ns_{n}$ has been built.
\begin{enumerate}
\item If $\ns_{n}$ is initial, or there exist $i < n$ and a loop from $\ns_{i}$ to $\ns_{n}$, then the play ends, and \prover\ wins.
\item Otherwise, if $\ns_{n}$ is not saturated, then $\ns_{n+1}$ is the premise of $\mathsf{sel}(\ns_{n})$ if it has one premise, and the premise chosen by \refuter\ if it has two premises.
\item Otherwise, if $\logic = \igrz$ and some component of $\ns_{n}$ contains an output formula of the form $A \iimp B^{\outp}$ or $\Box A^{\outp}$, then \prover\ chooses such an output formula and applies $\iimpr_{\mi}$ or $\boxr_{\mi}$ to it, respectively. In the first case, $\ns_{n+1}$ is the premise; in the second case, $\ns_{n+1}$ is the premise chosen by \refuter.
\item Otherwise, the play ends, and \refuter \ wins.
\end{enumerate}
\refuter \ also wins every infinite play.

A \emph{run} of $\gm(\ns)$ is a sequence built according to clauses (2)--(4), and to the first part of clause (1), but disregarding the condition on loops. We refer to a non-wellfounded proof of $\ns$ as \emph{search-based} \iffi each of its branches is a run of $\gm(\ns)$, possibly with different choices of \prover \ along different branches.
\end{definition}

We remark that whether \prover \ has won is determined by a finite prefix of the play, and the play ends as soon as this happens. Hence, the set of plays won by \prover\ is open, and the following is an instance of the Gale--Stewart theorem~\cite{GalSte53}.

\begin{lemma}[Determinacy]\label{lem:determinacy}
For every nested sequent $\ns$, either \prover\ or \refuter\ has a winning strategy in $\gm(\ns)$.
\end{lemma}

\begin{lemma}\label{lem:prover-wins}
If \prover\ has a winning strategy in $\gm(\ns)$, then $\cyc{\nx} \provesnwf \ns$.
\end{lemma}

\begin{proof} Let $\strp$ be a winning strategy for \prover \ and let $T_{\strp}$ be the tree of plays consistent with $\strp$. At each inner node of $T_{\strp}$, either the rule instance $\mathsf{sel}(\ns_{n})$ or the jump rule chosen by $\strp$ is applied, and all of its premises occur as children, since both choices of \refuter \ are accounted for. Hence, $T_{\strp}$ is finitely branching, and as every play consistent with $\strp$ is won by \prover \ at a finite stage, $T_{\strp}$ has no infinite branch. By K\H{o}nig's lemma, $T_{\strp}$ is finite. It is therefore a finite derivation of $\ns$ whose leaves are either initial or such that there is a loop from an earlier node on their branch. The latter leaves serve as buds with the earlier nodes companions, and therefore, we obtain a cyclic proof of $\ns$.
\end{proof}

The \emph{critical formula} of a name $\namei.j$ introduced by the strict premise of $\dial$ or $\boxr_{\ast}$ is the auxiliary formula of the new component, i.e., $A^{\inp}$ or $A^{\outp}$, respectively. The following lemma states that a repetition of a critical formula along a path of nestings yields a loop, provided that no deleting step occurs between the creation of the two names.

\begin{lemma}[Phase Lemma]\label{lem:phase}
Let $\ns_{0}, \ns_{1}, \ldots$ be a run, and let $\namei_{1}, \namei_{2}$ be names created at stages $s_{1} < s_{2}$ with the same critical formula such that $\namei_{1} \rchs \namei_{2}$ in $\ns_{s_{2}}$ and no deleting step occurs at a stage in $(s_{1}, s_{2}]$. Then, $(v, \namei_{1})$ is a loop from $\ns_{s_{1}}$ to $\ns_{s_{2}}$, where $v(\namei_{1}) := \namei_{2}$ and $v(\nameii) := \nameii$ for all $\nameii \neq \namei_{1}$.
\end{lemma}

\begin{proof} At stage $s_{1}$, the component $\namei_{1}$ is a leaf whose only formula is its critical formula, which also occurs in $\namei_{2}$ at stage $s_{2}$. Since no formula is removed at stages in $(s_{1}, s_{2}]$, every other component of $\ns_{s_{1}}$ is contained in its counterpart in $\ns_{s_{2}}$, which establishes (L1). For (L2), the edges of $\ns_{s_{1}}$ not involving $\namei_{1}$ remain in the image, and the edge from the parent $\nameii$ of $\namei_{1}$ to $\namei_{1}$ is mapped to $\nameii \rchs \namei_{2}$. Condition (L3) holds by assumption, and (L4) holds since $v$ is the identity on all names other than $\namei_{1}$.
\end{proof}

\begin{corollary}\label{cor:finite-phases}
Let $\ns_{0}, \ns_{1}, \ldots$ be a run in which no position has a loop from an earlier position. Then, every maximal segment of the run consisting of applications of saturation rules is finite. If $\logic = \grz$, then the run itself is finite.
\end{corollary}

\begin{proof} A segment of applications of saturation rules is free of deleting steps, and each of its steps is productive. If the segment is infinite, then infinitely many names are created in it, since each component can receive only finitely many formulae. Moreover, each component receives at most one new child for every formula $\dia A^{\inp}$ and, if $\logic = \grz$, for every formula $\Box A^{\outp}$, since productive instances apply only to violated saturation conditions and no formula is removed.

Therefore, the names created in the segment span a finitely branching tree with infinitely many nodes. By K\H{o}nig's lemma, it contains an infinite path, and since there are only finitely many critical formulae, two names on this path share a critical formula. Lemma~\ref{lem:phase} then yields a loop, which gives a contradiction. Note that if $\logic = \grz$, then every step of a run is an application of a saturation rule, so the run itself is finite.
\end{proof}

\subsection{Cycle Recognition: The Infinite Path Lemma}\label{subsec:infinite-path}


We now prove one of our central results, namely, along any run, an infinite path of nestings in the limit forces the existence of a loop. For $\ngrz$, this is immediate from Corollary~\ref{cor:finite-phases}, since every infinite run contains a loop. However, for $\nigrz$, it requires Kruskal's tree theorem (discussed below). The result yields our cycle recognition theorem (Theorem~\ref{thm:cycle-recognition}) for search-based non-wellfounded proofs.

We use the following version of Kruskal's tree theorem~\cite{Kru60}. A \emph{well-quasi-order} is a reflexive and transitive relation $\preceq$ on a set $Q$ such that every infinite sequence $q_{1}, q_{2}, \ldots$ over $Q$ contains indices $i < j$ with $q_{i} \preceq q_{j}$.

\begin{theorem}[Kruskal~\cite{Kru60}]\label{thm:kruskal}
Let $(Q, \preceq)$ be a well-quasi-order, and let $T_{1}, T_{2}, \ldots$ be finite rooted trees whose nodes are labeled with elements of $Q$. Then, there exist $i < j$ and an injective map $e$ from the nodes of $T_{i}$ to the nodes of $T_{j}$ such that, for all nodes $x$ and $y$ of $T_{i}$, if $y$ is a strict descendant of $x$, then $e(y)$ is a strict descendant of $e(x)$, and the label of $x$ is $\preceq$-below the label of $e(x)$.
\end{theorem}

We apply this theorem to labels consisting of Gentzen sequents built from formulae in $\sufo(\ns)$, possibly paired with an element of a finite set of \emph{marks}. We order these labels by inclusion on the first component and by equality on the second. The resulting order is a finite partial order and therefore a well-quasi-order. For a nested sequent $\nsii$ and a name $\namei \in V_{\nsii}$, we write $\subtr{\nsii}{\namei}$ for the \emph{sub-seq-tree} of $\nsii$ rooted at $\namei$. It consists of the $\namei$-component together with all components whose names extend $\namei$, each labeled by its Gentzen sequent.

\begin{theorem}[Infinite Path Lemma]\label{thm:infinite-path} Let $\branch = \ns_{0}, \ns_{1}, \ldots$ be an infinite run of $\gm(\ns)$ such that its limit seq-tree contains an infinite path. Then, there exist $i < j$ and a loop from $\ns_{i}$ to $\ns_{j}$.
\end{theorem}

\begin{proof}
Let $\pi = \namei_{0} \chd \namei_{1} \chd \namei_{2} \chd \cdots$ be an infinite path in the limit seq-tree $\tr{\branch}$, where we may assume that $\namei_{0} = \rt$. If $\logic = \grz$, the claim follows from Corollary~\ref{cor:finite-phases}, since a run in which no position has a loop from an earlier position is finite. Hence, we may assume that $\logic = \igrz$. We distinguish whether $\branch$ contains (1) finitely many deleting steps or (2) infinitely many deleting steps.

(1) Suppose there are finitely many deleting steps. Let $s$ be a stage after the last deleting step. Only finitely many names of $\pi$ exist at stage $s$, so the names on $\pi$ from some point on are created after $s$ by strict premises of $\dial$. Two of them share a critical formula, and Lemma~\ref{lem:phase} yields a loop.

(2) Suppose there are infinitely many deleting steps. Let $\nspos_{1}, \nspos_{2}, \ldots$ be the nested sequents of $\branch$ immediately after the deleting steps, in order, and let $\nameii_{k}$ be the name of the component containing the principal formula of the $k$th deleting step. By the shape of $\iimpr_{\mi}$ and $\boxr_{\mi}$, we have:
\begin{enumerate}[label=\textup{(O)}, ref=\textup{(O)}, leftmargin=3.2em, labelwidth=2.6em, labelsep=0.6em, align=left]
\item\label{it:O} The only output formulae in $\nspos_{k}$ are $A \iimp B^{\outp}$ and $B^{\outp}$ in $\nameii_{k}$, or $\Box A^{\outp}$ in $\nameii_{k}$ and $A^{\outp}$ in the new child $\zeta_{k}$ of $\nameii_{k}$.
\end{enumerate}
Let $U$ be the set of names $\theta$ of $\tr{\branch}$ such that $\theta \rch \nameii_{k}$ holds for infinitely many $k$. The root $\rt$ belongs to $U$. Starting from the root, we descend through $U$ as follows. At a name $\theta \in U$, we stop if $\theta = \nameii_{k}$ for infinitely many $k$ or if no child of $\theta$ belongs to $U$; otherwise, some child of $\theta$ belongs to $U$, and we descend to it. This yields the following exhaustive case distinction:
\begin{enumerate}[label=\textup{(C\arabic*)}, ref=\textup{(C\arabic*)}, leftmargin=3.2em, labelwidth=2.6em, labelsep=0.6em, align=left]
\item\label{it:C1} the descent stops at a name $\theta \in U$ with $\theta = \nameii_{k}$ for infinitely many $k$;
\item\label{it:C2} the descent stops at a name $\theta \in U$ with $\theta = \nameii_{k}$ for only finitely many $k$, and no child of $\theta$ belongs to $U$;
\item\label{it:C3} the descent never stops, and thus produces an infinite path in $U$.
\end{enumerate}
We treat the three cases in turn. In each case, we construct an infinite sequence of finite labeled trees, apply Theorem~\ref{thm:kruskal}, and read off a loop from the resulting embedding. We repeatedly use the following observations, which are immediate from Lemma~\ref{lem:persistence-structure} and (O): input formulae persist, names and edges persist, and in $\nspos_{k}$, output formulae occur only in $\nameii_{k}$ and $\zeta_{k}$.

\textbf{(C1)} Suppose $\theta \in U$ satisfies $\theta = \nameii_{k}$ for infinitely many $k$. As there are finitely many rules and formulae, there is an infinite set $K$ of indices $k$ such that the deleting steps with $k \in K$ apply the same rule to the same principal formula in $\theta$. We choose $a_{1} < a_{2} < \cdots$ and $k_{1} < k_{2} < \cdots$ in $K$ such that the length of $\namei_{a_{m}}$ exceeds that of $\theta$ by at least two and $\namei_{a_{m}}$ is created before $\nspos_{k_{m}}$. Then, $\theta$ and the new child $\zeta_{k_{m}}$ (if one exists) lie outside $\subtr{\nspos_{k_{m}}}{\namei_{a_{m}}}$, as both are shorter than $\namei_{a_{m}}$. Applying Theorem~\ref{thm:kruskal} to the trees $\subtr{\nspos_{k_{m}}}{\namei_{a_{m}}}$ yields $m < m'$ and an embedding $e$ of $\subtr{\nspos_{k_{m}}}{\namei_{a_{m}}}$ into $\subtr{\nspos_{k_{m'}}}{\namei_{a_{m'}}}$. We define $v$ on $V_{\nspos_{k_{m}}}$ by $v(\nameiv) := e(\nameiv)$ for $\nameiv$ in $\subtr{\nspos_{k_{m}}}{\namei_{a_{m}}}$, $v(\zeta_{k_{m}}) := \zeta_{k_{m'}}$ if the rule is $\boxr_{\mi}$, and $v(\nameiv) := \nameiv$ otherwise. We claim that $(v, \namei_{a_{m}})$ is a loop from $\nspos_{k_{m}}$ to $\nspos_{k_{m'}}$.
\begin{enumerate}[label=\textup{(L\arabic*)}, ref=\textup{(L\arabic*)}, leftmargin=3.2em, labelwidth=2.6em, labelsep=0.6em, align=left]
\item Inside the subtree, (L1) holds by the choice of $e$. The new child $\zeta_{k_{m}}$ contains only $A^{\outp}$, which also occurs in $\zeta_{k_{m'}}$. The component $\theta$ has the same output formulae in $\nspos_{k_{m}}$ and $\nspos_{k_{m'}}$, since the same rule is applied to the same formula, and its input formulae persist. All other components contain no output formulae in $\nspos_{k_{m}}$.

\item Edges inside the subtree are mapped to strict reachability by $e$. The edge from $\namei_{a_{m}-1}$ to $\namei_{a_{m}}$ is mapped to $\namei_{a_{m}-1} \rchs e(\namei_{a_{m}})$, since $e(\namei_{a_{m}})$ lies in the subtree of $\namei_{a_{m'}}$ and $a_{m'} > a_{m}$. The edge from $\theta$ to $\zeta_{k_{m}}$ is mapped to $\theta \chd \zeta_{k_{m'}}$, and all other edges persist.

\item We have $\namei_{a_{m}} \rchs e(\namei_{a_{m}})$, as just observed.

\item Names created before $\namei_{a_{m}}$ lie outside the subtree of $\namei_{a_{m}}$ and differ from $\zeta_{k_{m}}$, which is created at $\nspos_{k_{m}}$; hence, they are mapped to themselves.
\end{enumerate}

\textbf{(C2)} Suppose $\theta \in U$ satisfies $\theta = \nameii_{k}$ for only finitely many $k$, and no child of $\theta$ belongs to $U$. Let $I$ be the set of indices $k$ with $\theta \rchs \nameii_{k}$. Since $\theta \in U$, the set $I$ is infinite. Each $\nameii_{k}$ with $k \in I$ lies below exactly one child of $\theta$, and each child $\kappa$ of $\theta$ lies above $\nameii_{k}$ for only finitely many $k$, as $\kappa \notin U$. Hence, $\theta$ has infinitely many children $\kappa$ such that $\kappa \rch \nameii_{k}$ for some $k$. 

If $\pi$ passes through $\theta$, let $\theta_{\pi}$ be the child of $\theta$ on $\pi$; otherwise, no child is excluded. We choose, by recursion on $m$, an index $a_{m} > a_{m-1}$ such that $\namei_{a_{m}}$ is created after $\theta$ and after $\nspos_{k_{m-1}}$ (if $m > 1$) and the length of $\namei_{a_{m}}$ exceeds that of $\theta$ by at least two, then a child $\kappa_{m}$ of $\theta$, distinct from $\theta_{\pi}$, that is created after $\namei_{a_{m}}$, and finally an index $k_{m}$ with $\kappa_{m} \rch \nameii_{k_{m}}$. Since $\nameii_{k_{m}}$ exists only after $\kappa_{m}$ is created, we obtain $k_{1} < k_{2} < \cdots$.

The subtrees of $\namei_{a_{m}}$ and $\kappa_{m}$ in $\nspos_{k_{m}}$ are disjoint, and by (O) all output formulae of $\nspos_{k_{m}}$ lie in the subtree of $\kappa_{m}$. Let $\Sigma_{m}$ be the labeled tree consisting of a fresh root with the two children $\namei_{a_{m}}$ and $\kappa_{m}$, below which the subtrees $\subtr{\nspos_{k_{m}}}{\namei_{a_{m}}}$ and $\subtr{\nspos_{k_{m}}}{\kappa_{m}}$ are attached, where the fresh root, $\namei_{a_{m}}$, and $\kappa_{m}$ receive three distinct marks. Theorem~\ref{thm:kruskal} yields $m < m'$ and an embedding $e$ of $\Sigma_{m}$ into $\Sigma_{m'}$. Since marks are preserved, $e$ maps $\namei_{a_{m}}$ to $\namei_{a_{m'}}$ and $\kappa_{m}$ to $\kappa_{m'}$, and hence embeds the two subtrees of $\Sigma_{m}$ into the corresponding subtrees of $\Sigma_{m'}$.

We define $v := e$ on these two subtrees and $v(\nameiv) := \nameiv$ otherwise, and claim that $(v, \namei_{a_{m}})$ is a loop from $\nspos_{k_{m}}$ to $\nspos_{k_{m'}}$. Condition (L1) holds inside both subtrees by the choice of $e$, and outside them since all output formulae of $\nspos_{k_{m}}$ lie in the subtree of $\kappa_{m}$. For (L2), the edge from $\theta$ to $\kappa_{m}$ is mapped to $\theta \chd \kappa_{m'}$, the edge from $\namei_{a_{m}-1}$ to $\namei_{a_{m}}$ is mapped to $\namei_{a_{m}-1} \rchs \namei_{a_{m'}}$, and all other edges persist or are handled by $e$. Condition (L3) holds since $\namei_{a_{m}} \rchs \namei_{a_{m'}}$. For (L4), every name created before $\namei_{a_{m}}$ lies outside the subtree of $\namei_{a_{m}}$, and also outside the subtree of $\kappa_{m}$, because $\kappa_{m}$ is created after $\namei_{a_{m}}$; hence, it is mapped to itself.

\textbf{(C3)} Suppose the descent produces an infinite path $\eta_{0} \chd \eta_{1} \chd \cdots$ in $U$. We choose $n_{1} < n_{2} < \cdots$ and $k_{1} < k_{2} < \cdots$ such that $\eta_{n_{m}} \rch \nameii_{k_{m}}$. By (O), all output formulae of $\nspos_{k_{m}}$ lie in $\subtr{\nspos_{k_{m}}}{\eta_{n_{m}}}$. Theorem~\ref{thm:kruskal} yields $m < m'$ and an embedding $e$ of $\subtr{\nspos_{k_{m}}}{\eta_{n_{m}}}$ into $\subtr{\nspos_{k_{m'}}}{\eta_{n_{m'}}}$. We define $v := e$ on this subtree and $v(\nameiv) := \nameiv$ otherwise. Then, $(v, \eta_{n_{m}})$ is a loop from $\nspos_{k_{m}}$ to $\nspos_{k_{m'}}$ as we now argue.

Condition (L1) holds inside the subtree by the choice of $e$ and outside since all output formulae of $\nspos_{k_{m}}$ lie inside. For (L2), the edge from the parent of $\eta_{n_{m}}$ (if one exists) is mapped to strict reachability, since $e(\eta_{n_{m}})$ lies strictly below $\eta_{n_{m}}$. Condition (L3) holds for the same reason. Finally, condition (L4) holds as names created before $\eta_{n_{m}}$ lie outside its subtree.
\end{proof}

The infinite path lemma explains the shape of condition (L4). In Cases (C1) and (C2), the loop moves components created after the progress name, such as $\zeta_{k_{m}}$ and the subtree of $\kappa_{m}$, sideways to components that are not their descendants, and this is why (L4) constrains only names created before the progress name. Cycle recognition follows as a consequence.

\begin{theorem}[Cycle Recognition]\label{thm:cycle-recognition}
Every search-based non-wellfounded proof of $\ns$ in $\nx$ can be transformed into a cyclic proof of $\ns$. 
\end{theorem}

\begin{proof} Every infinite branch of a non-wellfounded proof is progressing, so its limit seq-tree contains an infinite path by Lemma~\ref{lem:progress-path}. By Theorem~\ref{thm:infinite-path}, it contains a node to which there is a loop from an earlier node. Pruning every branch at the first such node yields a finitely branching tree without infinite branches, which is finite by K\H{o}nig's lemma. Its leaves are initial or buds, and choosing the corresponding companions and loops yields a cyclic proof.
\end{proof}

Theorem~\ref{thm:cycle-recognition} applies only to search-based non-wellfounded proofs. This mirrors the setting of linear nested sequents for $\mathsf{LTL}$, where cycle recognition is not carried out for arbitrary non-wellfounded proofs, but only for those satisfying a normal form property, namely the \emph{saturation recurrence property}~\cite{LyoZen26}. The infinite path lemma plays the role of this property here, since it guarantees that every infinite branch of a search-based proof contains a loop at which it can be pruned. For \emph{arbitrary} non-wellfounded proofs, Theorem~\ref{thm:characterization} below only shows that a cyclic proof of the same nested sequent exists, and its proof passes through the semantics, so it provides no explicit pruning procedure.

\subsection{Counter-Model Extraction and Completeness}\label{subsec:countermodel}

Let $\strr$ be a winning strategy for \refuter\ in $\gm(\ns)$, and let $T_{\strr}$ be the tree of all plays consistent with $\strr$, which contains every choice of \prover. We write $\satp(\strr)$ for the set of nodes of $T_{\strr}$ labeled with saturated nested sequents. Identifying each node with its label, we write $\nsii \sqsubseteq \nsiii$ for $\nsii, \nsiii \in \satp(\strr)$ \iffi $\nsiii$ is a descendant of, or equal to, $\nsii$ in $T_{\strr}$. 

Our counter-model extraction adapts the procedure of~\cite{Lyo26} for intuitionistic tense logics. The worlds are the components of saturated nested sequents, and the intuitionistic order is given directly by the tree order of $T_{\strr}$.

\begin{definition}[Counter-Model]\label{def:countermodel}
The model $\M_{\strr} = (\W_{\strr}, \leq_{\strr}, \R_{\strr}, \V_{\strr})$ is defined as follows:
\begin{itemize}
\item $\W_{\strr} := \set{(\nsii, \namei) \mid \nsii \in \satp(\strr) \text{ and } \namei \in V_{\nsii}}$;
\item $(\nsii, \namei) \leq_{\strr} (\nsiii, \namei')$ \iffi $\namei = \namei'$ and $\nsii \sqsubseteq \nsiii$;
\item $(\nsii, \namei) \R_{\strr} (\nsiii, \namei')$ \iffi $\nsii = \nsiii$ and $\namei \rchs_{\nsii} \namei'$;
\item $\V_{\strr}(\nsii, \namei) := \set{p \in \atm \mid p^{\inp} \in L_{\nsii}(\namei)}$.
\end{itemize}
\end{definition}

\begin{lemma}\label{lem:countermodel-frame}
$\M_{\strr}$ is a model, and it is classical if $\logic = \grz$.
\end{lemma}

\begin{proof}
Clearly, $\leq_{\strr}$ is a pre-order and $\R_{\strr}$ is transitive. Conditions (F1) and (F2) and the monotonicity condition (M) follow from the persistence of names, edges, and input formulae along plays (Lemma~\ref{lem:persistence-structure}). For instance, for (F2), if $(\nsii, \namei) \R_{\strr} (\nsii, \nameii) \leq_{\strr} (\nsiii, \nameii)$, then $\namei \rchs_{\nsiii} \nameii$, and so $(\nsii, \namei) \leq_{\strr} (\nsiii, \namei) \R_{\strr} (\nsiii, \nameii)$. 

If $\logic = \grz$, then \prover\ never moves, and by Corollary~\ref{cor:finite-phases}, $T_{\strr}$ consists of a single finite play; this play is won by \refuter, so it ends with a saturated nested sequent, which is the only element of $\satp(\strr)$. Hence, $\leq_{\strr}$ is the identity relation, which is symmetric, and (T) holds since $\R_{\strr}$ is the strict descendant relation of a finite tree.

Suppose $\logic = \igrz$, and suppose for a contradiction that there is an infinite path $(\nsii_{1}, \namei_{1}) \leq_{\strr} (\nsii_{2}, \namei_{1}) \R_{\strr} (\nsii_{2}, \namei_{2}) \leq_{\strr} (\nsii_{3}, \namei_{2}) \R_{\strr} (\nsii_{3}, \namei_{3}) \leq_{\strr} \cdots$, i.e., $\nsii_{1} \sqsubseteq \nsii_{2} \sqsubseteq \cdots$ and $\namei_{n} \rchs_{\nsii_{n+1}} \namei_{n+1}$ for all $n$. Since each $\nsii_{n}$ is finite, infinitely many of the $\nsii_{n}$ are distinct, so they lie on an infinite play $\branch$ consistent with $\strr$. The names $\namei_{1}, \namei_{2}, \ldots$ then witness an infinite path in the limit seq-tree of $\branch$. By Theorem~\ref{thm:infinite-path}, $\branch$ contains a position to which there is a loop from an earlier position, at which \prover\ wins by clause (1) of Definition~\ref{def:game}. This contradicts the fact that $\branch$ is consistent with $\strr$.
\end{proof}

\begin{lemma}[Truth Lemma]\label{lem:truth}
For all $(\nsii, \namei) \in \W_{\strr}$ and $A \in \lang$:
\begin{enumerate}
\item if $A^{\inp} \in L_{\nsii}(\namei)$, then $\M_{\strr}, (\nsii, \namei) \sat A$;
\item if $A^{\outp} \in L_{\nsii}(\namei)$, then $\M_{\strr}, (\nsii, \namei) \nsat A$.
\end{enumerate}
\end{lemma}

\begin{proof}
By induction on $A$. Note that no element of $\satp(\strr)$ is initial, as \refuter \ wins all plays consistent with $\strr$, and that the $\Rr_{\strr}$-successors of $(\nsii, \namei)$ are exactly the worlds $(\nsii, \nameii)$ with $\namei \rch_{\nsii} \nameii$.
\begin{itemize}

\item For atoms and $\bot$, the claim follows from the definition of $\V_{\strr}$ and the fact that $\nsii$ is not initial; the cases of $\land$ and $\lor$ follow from (S1) and (S2).

\item If $A \iimp B^{\inp} \in L_{\nsii}(\namei)$ and $(\nsii, \namei) \leq_{\strr} (\nsiii, \namei)$, then $A \iimp B^{\inp} \in L_{\nsiii}(\namei)$, so (S3) and IH yields $\M_{\strr}, (\nsiii, \namei) \nsat A$ or $\M_{\strr}, (\nsiii, \namei) \sat B$.

\item If $\Box A^{\inp} \in L_{\nsii}(\namei)$, then for all $(\nsiii, \namei) \geq_{\strr} (\nsii, \namei)$ and all $\nameii$ with $\namei \rch_{\nsiii} \nameii$, we have $\Box A^{\inp} \in L_{\nsiii}(\namei)$ and so $A^{\inp} \in L_{\nsiii}(\nameii)$ by (S4); the claim follows by IH. The case $\dia A^{\outp} \in L_{\nsii}(\namei)$ is similar, using (S4) within $\nsii$.

\item If $\dia A^{\inp} \in L_{\nsii}(\namei)$, then by (S5), $A^{\inp}$ occurs in $\namei$ itself or in a child $\namei.j$ of $\namei$, which yields an $\Rr_{\strr}$-successor of $(\nsii, \namei)$ satisfying $A$ by IH.

\item Let $A \iimp B^{\outp} \in L_{\nsii}(\namei)$. If $\logic = \grz$, then $A^{\inp}, B^{\outp} \in L_{\nsii}(\namei)$ by (S6) and the claim follows by IH. If $\logic = \igrz$, then \prover\ may apply $\iimpr_{\mi}$ to $A \iimp B^{\outp}$ in $\namei$ at $\nsii$, and this move occurs in $T_{\strr}$. Following $\strr$ from its premise, finitely many applications of saturation rules (Corollary~\ref{cor:finite-phases}) lead to some $\nsiii \in \satp(\strr)$ with $\nsii \sqsubseteq \nsiii$. As saturation rules do not delete formulae, $A^{\inp}, B^{\outp} \in L_{\nsiii}(\namei)$, so $\M_{\strr}, (\nsiii, \namei) \sat A$ and $\M_{\strr}, (\nsiii, \namei) \nsat B$ by IH, meaning, $\M_{\strr}, (\nsii, \namei) \nsat A \iimp B$.

\item Let $\Box A^{\outp} \in L_{\nsii}(\namei)$. If $\logic = \grz$, then by (S6), $A^{\outp}$ occurs in $\namei$ or in a child $\namei.j$ of $\namei$, which yields an $\Rr_{\strr}$-successor of $(\nsii, \namei)$ falsifying $A$. If $\logic = \igrz$, then \prover\ may apply $\boxr_{\mi}$ to $\Box A^{\outp}$ in $\namei$ at $\nsii$, and $\strr$ selects the reflexive or the strict premise. As before, we reach some $\nsiii \in \satp(\strr)$ with $\nsii \sqsubseteq \nsiii$ in which $A^{\outp}$ occurs either in $\namei$ or in a child $\namei.j$ of $\namei$. In the first case, $(\nsii, \namei) \leq_{\strr} (\nsiii, \namei) \Rr_{\strr} (\nsiii, \namei)$; in the second case, $(\nsii, \namei) \leq_{\strr} (\nsiii, \namei) \R_{\strr} (\nsiii, \namei.j)$. Either way, $\M_{\strr}, (\nsii, \namei) \nsat \Box A$ by IH.
\end{itemize}
The concludes the proof of the lemma.
\end{proof}

\begin{theorem}[Completeness]\label{thm:completeness}
Let $\ns$ be a nested sequent. Then:
\begin{enumerate}
\item If $\logic = \igrz$ and $\ns$ is valid, then $\cyc{\nx} \provesnwf \ns$.
\item If $\logic = \grz$ and $\ns$ is classically valid, then $\cyc{\nx} \provesnwf \ns$.
\end{enumerate}
\end{theorem}

\begin{proof} By Lemma~\ref{lem:determinacy}, either \prover\ or \refuter\ has a winning strategy in $\gm(\ns)$. In the former case, $\cyc{\nx} \provesnwf \ns$ by Lemma~\ref{lem:prover-wins}. Suppose \refuter\ has a winning strategy $\strr$. Before \prover\ moves for the first time, the play is determined by $\strr$ and consists of finitely many applications of saturation rules (Corollary~\ref{cor:finite-phases}), leading to some $\nsii_{0} \in \satp(\strr)$. Since these applications do not delete formulae, $L_{\ns}(\namei) \subseteq L_{\nsii_{0}}(\namei)$ for all $\namei \in V_{\ns}$, and every edge of $\ns$ is an edge of $\nsii_{0}$. By Lemmas~\ref{lem:countermodel-frame} and~\ref{lem:truth}, the interpretation $\namei \mapsto (\nsii_{0}, \namei)$ refutes $\ns$ on the (classical) model $\M_{\strr}$. This contradicts the assumption on $\ns$.
\end{proof}

\section{Corollaries and Further Properties}\label{subsec:consequences}
We now draw several consequences of our results. In Section~\ref{subsec:characterization}, we show that validity, non-wellfounded provability, and cyclic provability coincide, which yields the admissibility of $\cut$. We then turn to decidability and the FMP (Section~\ref{subsec:decidability}) and argue that $\igrz$ lacks the Craig interpolation property (Section~\ref{subsec:interpolation}). For $\igrz$, these results are obtained by transfer from $\igl$. Proposition~\ref{prop:sanity} and its proof relate the two logics in two ways: syntactically, through the translation $\gtr{(\cdot)}$, and semantically, since $\igrz$ is interpreted over the frames of $\igl$ through the reflexive closure $\Rr$ of the modal relation. We use the former to transfer decidability and the FMP, and the latter to transfer the failure of Craig interpolation.

\subsection{Characterization and Admissibility of Cut}\label{subsec:characterization}

Combining the results of Sections~\ref{sec:soundness}--\ref{sec:completeness}, we obtain that the semantic definition of $\igrz$ (respectively $\grz$) coincides with its non-wellfounded and cyclic proof-theoretic definitions.

\begin{theorem}[Characterization]\label{thm:characterization}
For every nested sequent $\ns$, the following are equivalent, where validity is understood classically if $\logic = \grz$:
\begin{enumerate}
\item $\ns$ is valid;
\item $\nwf{\nx} \provesnwf \ns$;
\item $\cyc{\nx} \provesnwf \ns$.
\end{enumerate}
In particular, for every formula $A$, we have $A \in \igrz$ \iffi $\nwf{\nigrz} \provesnwf A^{\outp}$ \iffi $\cyc{\nigrz} \provesnwf A^{\outp}$, and likewise for $\grz$ with $\ngrz$.
\end{theorem}

\begin{proof}
(1) implies (3) by Theorem~\ref{thm:completeness}; (3) implies (2) by Theorem~\ref{thm:unraveling}; and (2) implies (1) by Theorem~\ref{thm:nwf-soundness}.
\end{proof}

By the theorem above, we obtain the admissibility of the following cut rule in our systems:
\begin{center}
\AxiomC{$\ns\sbl A^{\inp} \sbr$}
\AxiomC{$\ns\sbl A^{\outp} \sbr$}
\RightLabel{$\cut$}
\BinaryInfC{$\ns\sbl \emptyset \sbr$}
\DisplayProof
\end{center}
where the context $\ns\sbl\cdot\sbr$ is the same in the premises and the conclusion, so that the \emph{cut formula} $A$ is added to the same component in both premises.

\begin{corollary}[Cut-Admissibility]\label{cor:cut}
The rule $\cut$ is admissible in $\nwf{\nx}$ and in $\cyc{\nx}$. 
\end{corollary}

\begin{proof}
Let $\namei$ name the component containing the hole of $\ns\sbl\cdot\sbr$. If an $\M$-interpretation $\mint{\cdot}$ refutes $\ns\sbl \emptyset \sbr$ on a model $\M$, then it refutes $\ns\sbl A^{\inp} \sbr$ if $\M, \mint{\namei} \sat A$, and $\ns\sbl A^{\outp} \sbr$ otherwise. Hence, $\cut$ preserves validity (and classical validity), and the claim follows from Theorem~\ref{thm:characterization}.
\end{proof}

The proof of Corollary~\ref{cor:cut} is semantic: rather than transforming a proof with cuts into a cut-free one, it relies on the soundness of $\cut$ with the cut-free completeness of our calculi. The same reasoning applies if $\cut$ is added as a rule to $\nx$, so that it may occur infinitely often along a branch of a non-wellfounded proof. Indeed, $\cut$ creates no names, deletes no formulae, is locally sound in the sense of Lemma~\ref{lem:local-soundness} (with $\mint{\cdot}' := \mint{\cdot}$), and lifts along homomorphisms as in Lemma~\ref{lem:lifting}, so the soundness arguments of Sections~\ref{sec:soundness} and~\ref{subsec:unraveling} extend to non-wellfounded and cyclic proofs with cuts, which can thus be replaced by cut-free ones. In either case, however, the cut-free proof is obtained from the validity of its conclusion rather than from the given proof, so no syntactic cut-elimination procedure results. We leave such a procedure, in the spirit of the continuous cut-elimination of Savateev and Shamkanov for their non-wellfounded calculus for $\grz$~\cite{SavSha21}, to future work (see Section~\ref{sec:conclusion}).

\subsection{Decidability and the Finite Model Property}\label{subsec:decidability}

For $\grz$, decidability and the FMP are well known~\cite[Theorem~5.51]{ChaZak97}, and they also follow from proof-search in $\ngrz$, which terminates.

\begin{corollary}[Decidability and FMP of $\grz$]\label{cor:grz-decidable}
For every nested sequent $\ns$, the game $\gm(\ns)$ for $\ngrz$ has a finite game tree. Consequently, cyclic provability in $\ngrz$, and hence membership in $\grz$, is decidable, and every formula not in $\grz$ is refuted on a finite classical model whose intuitionistic relation is the identity.
\end{corollary}

\begin{proof}
By Corollary~\ref{cor:finite-phases}, every play of $\gm(\ns)$ for $\ngrz$ is finite, and since the game tree is finitely branching, it is finite by K\H{o}nig's lemma. The winner can thus be determined effectively. If \refuter\ has a winning strategy $\strr$, then $\M_{\strr}$ is finite by the proof of Lemma~\ref{lem:countermodel-frame}, and it refutes $\ns$ by the proof of Theorem~\ref{thm:completeness}.
\end{proof}

For $\nigrz$, by contrast, plays of $\gm(\ns)$ may be infinite even when $\ns$ is not valid. This follows from the fact that \prover \ may, for instance, repeatedly apply $\boxr_{\mi}$ to the same formula $\Box A^{\outp}$, whose strict premises create infinitely many children of the same component without producing an infinite path of nestings (cf.~\cite{Lyo26}). Accordingly, the counter-models $\M_{\strr}$ may be infinite, and neither decidability nor the FMP of $\igrz$ follows from proof-search in $\nigrz$. Instead, we obtain both properties via the translation $\gtr{(\cdot)}$ from the recent result that $\igl$ has the FMP and is decidable~\cite{Fer26}.

\begin{theorem}[Decidability and FMP of $\igrz$]\label{thm:igrz-decidable}
$\igrz$ is decidable and has the finite model property.
\end{theorem}

\begin{proof} It was shown in~\cite{Fer26} that $\igl$ is decidable and has the FMP, where the frames for $\igl$ are exactly the frames of Definition~\ref{def:frame}. Suppose that $A \notin \igrz$. Then, $\gtr{A} \notin \igl$ by Proposition~\ref{prop:sanity}\ref{it:translation}, so there are a finite model $\M$ and a world $w$ of $\M$ such that $\M, w \nsat^{\igl} \gtr{A}$. As shown in Proposition~\ref{prop:sanity}\ref{it:translation}, $\M, w \sat A$ \iffi $\M, w \sat^{\igl} \gtr{A}$, and so $\M$ refutes $A$. Hence, $\igrz$ has the FMP. Moreover, $A \in \igrz$ \iffi $\gtr{A} \in \igl$, where $\gtr{A}$ is computable from $A$, so $\igrz$ is decidable.
\end{proof}

Alternatively, decidability follows from the FMP together with Theorem~\ref{thm:characterization}. Since cyclic proofs are finite objects whose correctness can be checked effectively, $\igrz$ is recursively enumerable, and by the FMP, so is its complement, as it is decidable whether a given finite structure is a model refuting a given formula.

\subsection{Failure of Craig Interpolation}\label{subsec:interpolation}

A logic $\mathsf{L}$ has the \emph{Craig interpolation property (CIP)} \iffi for all formulae $A$ and $B$ with $A \iimp B \in \mathsf{L}$, there is a formula $C$, all of whose atoms occur in both $A$ and $B$, such that $A \iimp C \in \mathsf{L}$ and $C \iimp B \in \mathsf{L}$. While $\grz$ has this property, and even the stronger Lyndon interpolation property~\cite{SavSha21}, Almeida, Bezhanishvili, and Lemal recently showed that $\ik$, $\isfour$, and $\igl$ lack it~\cite{AlmBezLem26}. Their argument applies to $\igrz$ as well: the finite frames on which it relies satisfy Definition~\ref{def:frame}, and it still goes through when the modalities are read via the reflexive closure $\Rr$ of the modal relation. We sketch the proof in Appendix~\ref{app:cip}.

\begin{theorem}[Failure of CIP for $\igrz$]\label{thm:igrz-no-cip}
$\igrz$ does not possess the Craig interpolation property.
\end{theorem}

In particular, $\igrz$ also lacks the Lyndon and uniform interpolation properties, both of which strengthen Craig interpolation.

\section{Concluding Remarks}\label{sec:conclusion}

We introduced intuitionistic Grzegorczyk logic $\igrz$, interpreted over the bi-relational frames of $\igl$ with the modalities read through the reflexive closure of the modal relation. In addition, we initiated the study of non-wellfounded and cyclic proofs in the nested sequent formalism, and used it to provide sound and complete calculi for $\grz$ and $\igrz$ in a uniform manner.

Our main technical contributions were to solve the unraveling and cycle recognition problems for nested sequents, i.e., to transform cyclic proofs into non-wellfounded ones and, conversely, to extract cyclic proofs from non-wellfounded ones. Both problems are well understood for Gentzen sequents, where buds and companions are identical, but they become substantially harder in more expressive formalisms. This is because repetitions no longer occur verbatim and instead arise from repetitive growth patterns.


In recent work on linear nested sequents for $\mathsf{LTL}$~\cite{LyoZen26}, unraveling required shifting rule applications forward along the sequent, relying on companions and buds being saturated and sharing their last component, and cycle recognition was obtained for non-wellfounded proofs satisfying a normal form, namely the saturation recurrence property. However, neither technique applies directly to tree-shaped nested sequents, so a new approach was needed. 

Ours rests on a notion of loop that is more liberal than the one used by Aguilera and Pacheco in their cyclic labeled calculus for $\igl$~\cite{AguPac25}. Their loops are injective, map relational atoms to relational atoms, and move no label upward or sideways. Ours may be non-injective and may stretch edges into paths and they only prevent components created before a designated progress component from moving upward or sideways. This liberality is what makes cycle recognition possible, since the loops found by proof-search may move components created after the progress component sideways. Yet, at the same time, our loops remain strict enough for unraveling.

For unraveling, we showed that loops are homomorphisms along which derivations can be lifted rule by rule, using the reachability-based propagation rules and cumulativity. This carries the derivation above a companion directly onto each of its buds, without shifting or saturation conditions, and yields a syntactic transformation of cyclic proofs into non-wellfounded proofs, giving soundness of cyclic proofs as a corollary (Theorem~\ref{thm:unraveling}). This relies on showing that every infinite branch of the unraveling is progressing even when it passes through several buds in turn, which we did by tracking the images of names under the composed loops and using the order of component creation.

For cycle recognition, we proved the infinite path lemma (Theorem~\ref{thm:infinite-path}), which stated that every branch of proof-search whose limit contains an infinite path of nestings contains a loop. For $\igrz$, whose calculus deletes output formulae, its proof combines a case analysis on the positions of these deletions with Kruskal's tree theorem. The lemma plays the role of the saturation recurrence property for $\mathsf{LTL}$, as it allows search-based non-wellfounded proofs to be pruned to cyclic proofs (Theorem~\ref{thm:cycle-recognition}). Combined with a proof-search game with an open winning condition, it also yields cut-free completeness.

We conclude with some directions for future work. First, although $\igrz$ is decidable and has the finite model property (Theorem~\ref{thm:igrz-decidable}), both results are obtained by transfer from $\igl$ and do not yield a decision procedure based on our calculi. Indeed, runs of the proof-search game for $\nigrz$ may be infinite without producing an infinite path of nestings, as components may generate unboundedly many children (cf.~\cite{Lyo26}), and the counter-models extracted from them may thus be infinite. It would be interesting to obtain a terminating proof-search procedure for $\nigrz$ that yields finite counter-models, as was done for intuitionistic tense logics~\cite{Lyo26}. Such a procedure would likely require loop-checking mechanisms that detect repetitions in breadth, and could also help determine the computational complexity of $\igrz$.

Second, we obtained the admissibility of $\cut$ semantically (Corollary~\ref{cor:cut}). A syntactic cut-elimination procedure for our non-wellfounded and cyclic calculi, e.g., via continuous cut-elimination as in~\cite{SavSha21}, would be of independent interest. 
Third, our techniques for unraveling and cycle recognition in the nested sequent formalism are not specific to $\grz$. They should apply to $\gl$ and $\igl$, whose calculi omit the reflexive premises and the reflexive cases of the propagation rules, and extend to further provability-like logics, e.g., over linear or G\"odel--Dummett frames, as well as to logics with additional modalities. 

Finally, in the spirit of~\cite{Lyo25a} for $\gl$, it would be worthwhile to relate our calculi through proof transformations to other proof systems for $\grz$, such as the finitary sequent calculi in~\cite{Avr84,BorGen86} and the non-wellfounded calculus of Savateev and Shamkanov~\cite{SavSha21}. Likewise, the resulting nested calculi for $\igl$ could be related to the labeled calculi of Das et al.~\cite{DasGieMar24} and Aguilera and Pacheco~\cite{AguPac25}.

\appendix

\section{Remaining Proofs}\label{app}

\begin{customlem}{\ref{lem:collapse}}
If $\M = (\W, \leq, \R, \V)$ is a classical model with $w \in \W$, then:
\begin{enumerate}

\item If $w \leq u$, then $\M, w \sat A$ \iffi $\M, u \sat A$;

\item $\M, w \sat A \iimp B$ \iffi $\M, w \nsat A$ or $\M, w \sat B$;

\item $\M, w \sat \Box A$ \iffi $\M, v \sat A$ for all $v \in \W$ such that $w \Rr v$.
\end{enumerate}
\end{customlem}

\begin{proof} Claim~\ref{it:collapse-inv} follows from Lemma~\ref{lem:basic-facts}\ref{it:persistence}, applied in both directions as $\leq$ is symmetric. In claims~\ref{it:collapse-imp} and~\ref{it:collapse-box}, the left-to-right directions follow by taking $u = w$ in the semantic clauses. For the converse of claim~\ref{it:collapse-imp}, if $w \leq u$ and $\M, u \sat A$, then $\M, w \sat A$ by claim~\ref{it:collapse-inv}, so $\M, w \sat B$, and hence $\M, u \sat B$ by claim~\ref{it:collapse-inv}. For the converse of claim~\ref{it:collapse-box}, suppose that $w \leq u$ and $u \Rr v$. By symmetry, $u \leq w$, so (F1) for $\Rr$ (Lemma~\ref{lem:basic-facts}\ref{it:reflexive-closure}) yields a $v'$ such that $w \Rr v'$ and $v \leq v'$. By assumption, $\M, v' \sat A$, and so $\M, v \sat A$ by claim~\ref{it:collapse-inv}.
\end{proof}

\begin{customlem}{\ref{lem:int-lift}}
Let $\ns$ be a nested sequent with $\namei \in V_{\ns}$, let $\M = (\W, \leq, \R, \V)$ be a model, and let $\mint{\cdot}$ be an $\M$-interpretation such that $\mint{\nameii} \R \mint{\nameii'}$ whenever $\nameii \chd_{\ns} \nameii'$. For every $w' \in \W$ with $\mint{\namei} \leq w'$, there exists an $\M$-interpretation $\mint{\cdot}'$ such that $\mint{\namei}' = w'$, $\mint{\nameii} \leq \mint{\nameii}'$ for all $\nameii \in V_{\ns}$, and $\mint{\nameii}' \R \mint{\nameii'}'$ whenever $\nameii \chd_{\ns} \nameii'$.
\end{customlem}

\begin{proof} Let $\rt = \namei_{0} \chd_{\ns} \namei_{1} \chd_{\ns} \cdots \chd_{\ns} \namei_{n} = \namei$ be the path from the root to $\namei$, i.e., the prefixes of $\namei$. We set $\mint{\namei_{n}}' := w'$ and, for $k = n-1, \ldots, 0$, use $\mint{\namei_{k}} \R \mint{\namei_{k+1}} \leq \mint{\namei_{k+1}}'$ and (F2) to choose $\mint{\namei_{k}}'$ such that $\mint{\namei_{k}} \leq \mint{\namei_{k}}' \R \mint{\namei_{k+1}}'$. Every other name of $\ns$ is of the form $\nameii.i$ with $\nameii \in V_{\ns}$, and we define $\mint{\nameii.i}'$ by induction on its length. Since $\mint{\nameii} \R \mint{\nameii.i}$ and $\mint{\nameii} \leq \mint{\nameii}'$, (F1) yields a world $\mint{\nameii.i}'$ such that $\mint{\nameii}' \R \mint{\nameii.i}'$ and $\mint{\nameii.i} \leq \mint{\nameii.i}'$. By construction, $\mint{\cdot}'$ has the desired properties.
\end{proof}

\begin{customlem}{\ref{lem:local-soundness}}
Let $\mint{\cdot}$ refute the conclusion $\ns$ of an instance of a rule of $\nx$ on a model $\M$. Then, the instance is not initial, and some premise $\nsii$ is refuted on $\M$ by an $\M$-interpretation $\mint{\cdot}'$ with $\mint{\nameii} \leq \mint{\nameii}'$ for all $\nameii \in V_{\ns}$.
\end{customlem}

\begin{proof} No interpretation refutes an instance of $\id$ or $\botl$, since $p$ cannot both hold and fail at a world, and $\bot$ never holds. For the remaining rules, let $\namei$ be the name of the component containing the principal formula. Since all rules are cumulative, the principal formula remains satisfied if it is an input formula or falsified if is an output formula in every premise. We make a case distinction on the rule applied.
\begin{itemize}
\item For $\conl$, $\disr$, $\disl$, and $\conr$, we take $\mint{\cdot}' := \mint{\cdot}$ and choose the premise according to the semantic clauses; e.g., if $\M, \mint{\namei} \sat A \lor B$, then $\mint{\cdot}$ refutes the left premise of $\disl$ if $\M, \mint{\namei} \sat A$, and the right premise otherwise.
\item For $\iimpl$, since $\leq$ is reflexive, $\M, \mint{\namei} \sat A \iimp B$ implies $\M, \mint{\namei} \nsat A$ or $\M, \mint{\namei} \sat B$, so $\mint{\cdot}' := \mint{\cdot}$ refutes the left or the right premise.
\item For $\iimpr_{\mc}$, $\M$ is classical, so $\M, \mint{\namei} \nsat A \iimp B$ implies $\M, \mint{\namei} \sat A$ and $\M, \mint{\namei} \nsat B$ by Lemma~\ref{lem:collapse}, and $\mint{\cdot}' := \mint{\cdot}$ refutes the premise.
\item For $\iimpr_{\mi}$, there is a $w' \geq \mint{\namei}$ such that $\M, w' \sat A$ and $\M, w' \nsat B$, whence also $\M, w' \nsat A \iimp B$. Let $\mint{\cdot}'$ be given by Lemma~\ref{lem:int-lift}. Input formulae remain satisfied by Lemma~\ref{lem:basic-facts}\ref{it:persistence}, and the only output formulae of the premise are $A \iimp B$ and $B$ in $\namei$. Hence, $\mint{\cdot}'$ refutes the premise.
\item For $\boxl$ and $\diar$, the side condition $\namei \rch \nameii$ and condition~(1) of Definition~\ref{def:sequent-semantics} imply $\mint{\namei} \Rr \mint{\nameii}$, since $\R$ is transitive. Thus, $\M, \mint{\namei} \sat \Box A$ implies $\M, \mint{\nameii} \sat A$, and $\M, \mint{\namei} \nsat \dia A$ implies $\M, \mint{\nameii} \nsat A$, so $\mint{\cdot}' := \mint{\cdot}$ refutes the premise.
\item For $\dial$, if $\M, \mint{\namei} \sat A$, then $\mint{\cdot}' := \mint{\cdot}$ refutes the reflexive premise. Otherwise, by Lemma~\ref{lem:basic-facts}\ref{it:unfold-dia}, there is a $v$ with $\mint{\namei} \R v$ and $\M, v \sat A$, and the strict premise is refuted by the extension $\mint{\cdot}'$ of $\mint{\cdot}$ that maps the new name to $v$.
\item For $\boxr_{\ast}$, if $\M, \mint{\namei} \nsat A$, then $\mint{\cdot}' := \mint{\cdot}$ refutes the reflexive premise. Otherwise $\M, \mint{\namei} \sat A$. If $\ast = \mc$, then $\M$ is classical, and Lemma~\ref{lem:collapse} yields a $v$ such that $\mint{\namei} \Rr v$ and $\M, v \nsat A$. As $\M, \mint{\namei} \sat A$, we have $v \neq \mint{\namei}$ and hence $\mint{\namei} \R v$, so the strict premise of $\boxr_{\mc}$ is refuted by the extension $\mint{\cdot}'$ of $\mint{\cdot}$ mapping the new name to $v$. If $\ast = \mi$, then Lemma~\ref{lem:basic-facts}\ref{it:unfold-box} yields worlds $w' \geq \mint{\namei}$ and $v$ such that $w' \R v$ and $\M, v \nsat A$; note that also $\M, w' \nsat \Box A$. Let $\mint{\cdot}'$ be given by Lemma~\ref{lem:int-lift} for $w'$ and extend it by mapping the new name to $v$. As before, input formulae remain satisfied, and the only output formulae of the strict premise are $\Box A$ in $\namei$ and $A$ in the new component, so the strict premise is refuted.
\end{itemize}
In all cases, $\mint{\nameii} \leq \mint{\nameii}'$ holds for all $\nameii \in V_{\ns}$: in the cases with $\mint{\cdot}'$ extending or equal to $\mint{\cdot}$ by reflexivity of $\leq$, and in the two cases involving Lemma~\ref{lem:int-lift} by the lemma itself.
\end{proof}

\section{Failure of Craig Interpolation}\label{app:cip}

We sketch the proof of Theorem~\ref{thm:igrz-no-cip}, following the argument by which Almeida et al. show that certain extensions of $\ik$, including $\igl$, lack the CIP~\cite[Section~4]{AlmBezLem26}. We refer to~\cite{AlmBezLem26} for the definitions and routine verifications that we omit.

\begin{figure}[t]
\begin{tikzpicture}[>=stealth, every node/.style={inner sep=1pt}, x=1.15cm, y=1.05cm]
        \node (x0) at (0,0) {$x_{0}$};
        \node (x1) at (2,0) {$x_{1}$};
        \node (x2) at (0,2) {$x_{2}$};
        \node (a0) at (1,3) {$a_{0}$};
        \node (a1) at (0,3) {$a_{1}$};
        \node (a2) at (3,0.67) {$a_{2}$};
        \node (a3) at (0.67,1.33) {$a_{3}$};
        \node (a4) at (1.33,0.67) {$a_{4}$};
        \draw[->] (x0) -- (x2);
        \draw[->] (x0) -- (a3);
        \draw[->] (x0) -- (a4);
        \draw[->] (x1) -- (a0);
        \draw[->] (x1) -- (a2);
        \draw[->, dashed] (x0) -- (x1);
        \draw[->, dashed] (x2) -- (a1);
        \draw[->, dashed] (x2) -- (a0);
        \draw[->, dashed] (a3) -- (a0);
        \draw[->, dashed] (a4) -- (a2);
        \node at (1.5,-0.8) {$\mathcal{A}$};
\end{tikzpicture}
\hspace{1.6cm}
\begin{tikzpicture}[>=stealth, every node/.style={inner sep=1pt}, x=1.15cm, y=1.05cm]
        \node (z0) at (0,0) {$z_{0}$};
        \node (z1) at (2,0) {$z_{1}$};
        \node (z2) at (0,2) {$z_{2}$};
        \node (k0) at (1,3) {$k_{0}$};
        \node (k2) at (3,1) {$k_{2}$};
        \node (k3) at (0.67,1.33) {$k_{3}$};
        \node (k4) at (1.33,0.67) {$k_{4}$};
        \draw[->] (z0) -- (z2);
        \draw[->] (z0) -- (k3);
        \draw[->] (z0) -- (k4);
        \draw[->] (z1) -- (k0);
        \draw[->] (z1) -- (k2);
        \draw[->, dashed] (z0) -- (z1);
        \draw[->, dashed] (z2) -- (k0);
        \draw[->, dashed] (z2) -- (k2);
        \draw[->, dashed] (k3) -- (k0);
        \draw[->, dashed] (k4) -- (k2);
        \node at (1.5,-0.8) {$\mathcal{B}$};
\end{tikzpicture}
\caption{The frames $\mathcal{A}$ and $\mathcal{B}$ of~\cite[Figure~3]{AlmBezLem26}. Solid arrows depict $\leq$, with reflexive arrows omitted, and dashed arrows depict $\R$.\label{fig:abl-frames}}
\end{figure}
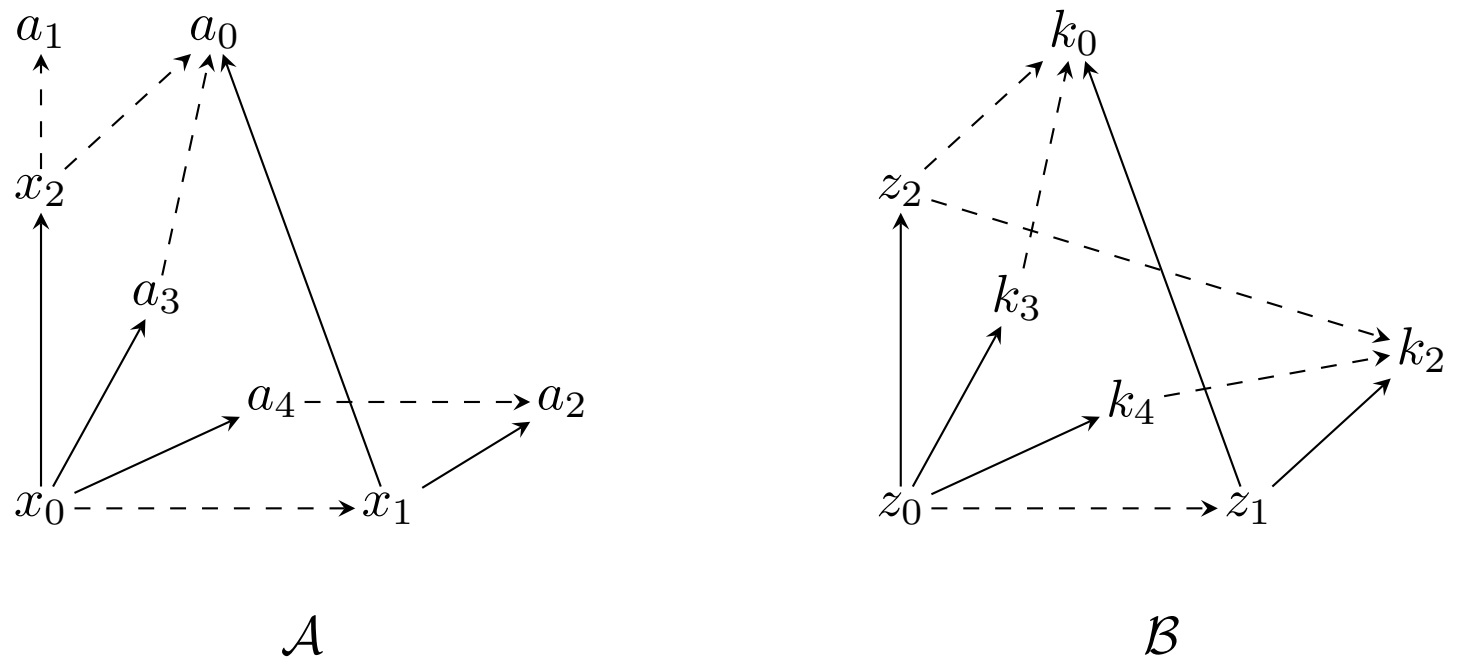

\begin{customthm}{\ref{thm:igrz-no-cip}}
$\igrz$ does not possess the Craig interpolation property.
\end{customthm}

\begin{proof}[Proof sketch] By the well-known connection between interpolation and amalgamation, Almeida et al. show that if a logic extending $\ik$ has the CIP, then its algebras have the amalgamation property~\cite[Proposition~3.6]{AlmBezLem26}. Using a duality for these algebras, they obtain the following \emph{co-amalgamation} property~\cite[Corollary~3.7]{AlmBezLem26}: if $f : \mathcal{A} \to \mathcal{B}$ and $g : \mathcal{C} \to \mathcal{B}$ are surjective FS-morphisms between finite frames that validate the logic and satisfy a technical condition~\cite[Definition~2.6(i)]{AlmBezLem26}, then there are a structure $\mathcal{D} = (D, \leq, \mathcal{S})$ satisfying (F1) and (F2) and surjective FS-morphisms $p_{1} : \mathcal{D} \to \mathcal{A}$ and $p_{2} : \mathcal{D} \to \mathcal{C}$ such that $f \circ p_{1} = g \circ p_{2}$. Here, \emph{FS-morphisms} are maps that preserve $\leq$ and the modal relation and satisfy certain back conditions~\cite[Definition~2.5]{AlmBezLem26}. This applies to $\igrz$, which extends $\ik$ by Proposition~\ref{prop:sanity}\ref{it:grzax}, with the modal relation of each frame read as its reflexive closure $\Rr$, in accordance with Definition~\ref{def:semantic-clauses}.

Now, let $\mathcal{A}$ and $\mathcal{B}$ be the frames of Figure~\ref{fig:abl-frames}, and let $\mathcal{C} := \mathcal{A}$. Let $f : \mathcal{A} \to \mathcal{B}$ map $x_{i}$ to $z_{i}$ for $i \in \set{0, 1, 2}$, $a_{0}$ to $k_{0}$, both $a_{1}$ and $a_{2}$ to $k_{2}$, $a_{3}$ to $k_{3}$, and $a_{4}$ to $k_{4}$, and let $g := s \circ f : \mathcal{C} \to \mathcal{B}$, where $s$ is the automorphism of $\mathcal{B}$ that swaps $k_{0}$ with $k_{2}$ and $k_{3}$ with $k_{4}$. (Almeida et al.\ use an isomorphic copy of $\mathcal{A}$ as the domain of $g$.) One checks that $\mathcal{A}$ and $\mathcal{B}$ satisfy Definition~\ref{def:frame}, and hence validate $\igrz$, and that, with $\Rr$ as the modal relation, they satisfy the technical condition and $f$ and $g$ are surjective FS-morphisms. 

Suppose, towards a contradiction, that $\igrz$ has the CIP, and let $\mathcal{D}$, $p_{1} : \mathcal{D} \to \mathcal{A}$, and $p_{2} : \mathcal{D} \to \mathcal{C}$ be as above. The idea is that the instance $z_{0} \leq z_{2}$ and $z_{0} \R z_{1}$ of (F1) in $\mathcal{B}$ is witnessed by both $k_{0}$ and $k_{2}$, whereas the corresponding instance in $\mathcal{A}$ is witnessed only by $a_{0}$, which $f$ and $g$ send to different worlds. Indeed, choose $u_{0} \in D$ with $p_{1}(u_{0}) = x_{0}$. As $x_{0} \leq x_{2}$ and $x_{0} \Rr x_{1}$, the back conditions for $p_{1}$ yield $u_{2}$ and $u_{1}$ such that $u_{0} \leq u_{2}$, $u_{0} \mathcal{S} u_{1}$, $p_{1}(u_{2}) = x_{2}$, and $x_{1} \leq p_{1}(u_{1})$. As $p_{1}$ preserves the modal relation, $p_{1}(u_{1})$ is an $\Rr$-successor of $x_{0}$ above $x_{1}$, so $p_{1}(u_{1}) = x_{1}$. Since $x_{i}$ is the only preimage of $z_{i}$ under both $f$ and $g$, we also have $p_{2}(u_{2}) = x_{2}$ and $p_{2}(u_{1}) = x_{1}$. By (F1) for $\mathcal{D}$, there is a $v \in D$ such that $u_{2} \mathcal{S} v$ and $u_{1} \leq v$. As $p_{1}$ and $p_{2}$ preserve both relations, $p_{1}(v)$ and $p_{2}(v)$ are $\Rr$-successors of $x_{2}$ above $x_{1}$, and $a_{0}$ is the only such world. Hence, $f(p_{1}(v)) = k_{0}$, whereas $g(p_{2}(v)) = k_{2}$, contradicting $f \circ p_{1} = g \circ p_{2}$.
\end{proof}


\bibliographystyle{asl}
\bibliography{bibliography}

\end{document}